\documentclass[11pt,a4paper]{article}
\pdfoutput=1
\usepackage{jheppub}
\usepackage{amsfonts}
\usepackage{bbm}
\usepackage{graphicx}
\usepackage{caption}
\usepackage{subcaption}
\usepackage{bigints}
\usepackage[normalem]{ulem}
\usepackage{slashed}
\usepackage{braket}
\usepackage{placeins}

 \def\g{\gamma}

\def\m{\mu}
\def\n{\nu}

\newcommand{\RN}[1]{%
  \textup{\uppercase\expandafter{\romannumeral#1}}%
}

\newcommand{\ndt}{\noindent}

\newcommand{\nn}{\nonumber}

\def\p{\partial}

\def\bea{\begin{eqnarray}}
\def\eea{\end{eqnarray}}
\def\be{\begin{equation}}
\def\ee{\end{equation}}
\def\ba{\begin{align}}
\def\ea{\end{align}}

\newcommand{\bem}{\begin{pmatrix}}
\newcommand{\eem}{\end{pmatrix}}

\def\={\;  = \;}
\def\+{\, + \,}

\def\rt2{\sqrt{2}}

\title{Thermal one point function, Lorentzian inversion formula and Interacting $O(N)$-CFT at finite temperature in the presence of a boundary}

\author{\small{Manirujjaman Chowdhury,}}
\author{\small{Rajesh Kumar Gupta}}

\affiliation{\small{Department of Physics, Indian Institute of Technology Ropar,
Rupnagar, Punjab 140001, India}}

\emailAdd{manirujjaman.25phz0013@iitrpr.ac.in, rajesh.gupta@iitrpr.ac.in}

\abstract{
In this article, we study the finite-temperature conformal field theory in the presence of a planar boundary. We explore the thermal one-point function of scalar and tensor operators. The thermal one-point function contains information about the boundary primary operators through the boundary OPE expansion. The Mellin transform provides an elegant way to encode this information given a thermal one-point function of a bulk primary operator. The poles in the Mellin function correspond to the physical scaling dimensions of the boundary primary operators, and the residues are the coefficients in the boundary OPE expansion. We show that the Mellin function interpolates between the bulk spectral function $a(\Delta, J)$ and the boundary spectral function $\hat a(\hat\Delta, \hat J)$. We also propose an analogue of the Lorentzian inversion formula that relates the Mellin function and the discontinuity in the thermal one-point function. Finally, we discuss the $\mathcal O(N)$ model at large $N$ at finite temperature in the presence of the planar boundary in $d=3$ and solve the gap equation.}
\makeatletter
\gdef\@fpheader{}
\makeatother

\begin{document}
\maketitle

\section{Introduction}
A conformal field theory is characterised by the knowledge of the conformal data that consist of scaling dimensions of primary operators and the three-point structure constants. In the last few decades, remarkable progress has been made in determining the data. There are several approaches, e.g. conformal bootstrap, Lorentzian inversion formula, that can determine or place bounds on the dimensions of the primary operators; see the review and references therein~\cite{Poland:2018epd}. When classifying classes of conformal field theories, a much richer class of conformal field theories is obtained when we introduce defects or boundaries. At criticality, with conformally invariant boundary conditions, the resultant system enjoys conformal symmetries of the defect/boundary. As a result of the partial breaking of the conformal symmetry, the correlation functions are less constrained; for example, the one-point function of a primary operator need not be vanishing, and two- and higher-point functions are determined only up to a function of conformal cross ratios. Even though it is less constraining, the subject has been a topic of intense research and exploration starting from the work~\cite{McAvity:1993ue,McAvity:1995zd}. Recent progress has been made in the several directions including operator expansions, bootstrap methods, displacement operators and Ward identities, renormalisation group flows, anomalies and holography~\cite{Liendo:2012hy, Jensen:2015swa, Herzog:2017kkj,Herzog:2017xha, Kobayashi:2018lil, Cuomo:2021rkm, Takayanagi:2011zk}.

Another approach to partially break the conformal symmetry is to consider the system at finite temperature. There are many reasons to investigate a CFT at finite temperature. For example, following the radial quantization, one can put the CFT on the infinite cylinder with states living on the sphere S$^{d}$ and the scaling dimensions map to the energy eigen value of the Hamiltonian. The temperature is introduced by compactifying the Euclidean time direction with periodicity $\tau\sim\tau+\beta$. A great deal can be learnt by studying the partition function of the system as a function of the background fields~\cite{Benjamin:2023qsc, Advant:2026cqt, Advant:2026zft}. For example, this provides a setup to obtain the generalization of the Cardy formula in higher-dimensional CFTs. At finite temperature, the conformal symmetry is broken to that of the translation and rotational symmetry. In such a case, all primaries, including the higher-spin operators, can have non-vanishing one-point functions given as
\be
\langle O^{\m_1...\m_\ell}(\tau,x)\rangle=b^{(s)}T^\Delta (e^{\m_1}...e^{\m_\ell}-\text{traces})\,,
\ee
where $e^\m$ is a vector along $\tau$-direction. An important problem is to determine the constant $b^{(s)}$. A Lorentzian inversion formula has been obtained that, given the discontinuity of the thermal Green's function, one can obtain the spectral function that encodes the scaling dimension as the poles and the constant one-point function as the residue at the pole~\cite{Iliesiu:2018fao}.

In this work, we will consider the CFT on the half space $\mathbb R^{d+1}_+$ with a planar boundary at $y=0$. The system has the conformal symmetry that preserves the boundary. The BCFT now has two classes of primary operators; one that lives in the bulk and another that lives on the boundary. In this case, only a bulk scalar primary operator of scaling dimension $\Delta$ can have a non-vanishing one-point function, which is
\be
\langle\mathcal O(\vec x,y)\rangle=\frac{a_{\mathcal O}}{(2y)^\Delta}\,.
\ee 
Here $a_{\mathcal O}$ is a theory-dependent constant. 
In this work, we are interested in boundary conformal field theory at finite temperature. For this, we will consider the CFT on S$^1_\beta\times\mathbb R^d_+$. In the presence of the boundary, the thermal one-point function becomes much more non-trivial. For example, the one-point function for a scalar operator is
\be\label{Unknownfn.1}
\langle\mathcal O(\tau, \vec x,y)\rangle=\frac{f(Ty)}{(2y)^\Delta}\,,
\ee 
where $f(Ty)$ is an unknown function. As we explain below, the unknown function $f(yT)$ encodes the scaling dimensions of the bulk and boundary primary operators; see also~\cite{Li:2026udh, Artico:2026rye} for the recent discussion.  
 Note that, the function needs to satisfy the following condition
\begin{align}
&f(yT)\rightarrow (2Ty)^\Delta b^{(s=0)}\,,\quad \text{as}\quad y\rightarrow\infty,\qquad\text{and}\nn\\
&f(yT)\rightarrow \frac{a_{\mathcal O}}{(2y)^\Delta}\,,\quad \text{as}\quad y\rightarrow 0\,.
\end{align}
Similar expressions can be given for the thermal one point function of the higher spin operators; however with more undetermined functions. If $n^\m$ in the direction normal to the boundary, then the thermal one point function of a spin-1 and symmetric traceless spin-2 operators have the form
\begin{align}\label{Unknownfn.2}
&\langle O^\m(\tau,\vec x,y)\rangle=\frac{1}{(2y)^\Delta}(f_\tau(yT)e^\m+f_y(yT)n^\m)\,,\nn\\
&\langle O^{\m\n}(\tau,\vec x,y)\rangle=\frac{1}{(2y)^\Delta}\Big((e^\m e^\n-\frac{\delta^{\m\n}}{d+1})f_{\tau\tau}(yT)+(n^\m n^\n-\frac{\delta^{\m\n}}{d+1})f_{yy}(yT)\nn\\
&\qquad\qquad\qquad\qquad\qquad\qquad+(e^\m n^\n+e^\n n^\m)f_{\tau y}(yT)\Big)\,.
\end{align}
From now on, we will set $\beta=1$. Similar to the scalar case, the unknown functions of $y$ appearing in the one-point function of the tensor operators encode the boundary conformal data. In this article, we report a generalisation of the Lorentzian inversion formula for the thermal one-point function, and obtain an analogue of the spectral function that encodes the boundary conformal data as its pole and residue.

In the presence of a boundary, the boundary primary operators provide a basis for the boundary channel decomposition. In this decomposition, a bulk operator of spin $\ell$ near the boundary $y\rightarrow0$ is given as the sum over boundary primary operators. The conservation of the angular momentum 
imposes a constraint on the boundary channel decomposition; that is, for a given spin $\ell$ of the bulk operator, the boundary channel sum includes the boundary primary operators of spin $j\leq \ell$. Thus, we have 
\be\label{bulk-boundaryOPE}
\mathcal O^{(\ell)}(\vec x,y)=\sum_{\hat{\mathcal O}^{(j)},j\leq\ell}\frac{b^{\mathcal O}_{\hat{\mathcal O}}}{y^{\Delta_{\mathcal O}-\Delta_{\hat{\mathcal O}}}}\Big(\hat{\mathcal O}^{(j)}(\vec x)+\text{decendent}\Big)\,.
\ee
The above expansion provides information content of the unknown functions in~\eqref{Unknownfn.1} and~\eqref{Unknownfn.2}. 
At $T=0$, the scalar one-point function receives contribution only from the boundary identity operators, whereas at $T\neq0$, all the boundary scalar operators contribute to the one-point function. 
Furthermore, for a BCFT with bulk energy-momentum tensor $T_{\m\n}$, there is a universal feature of the boundary channel decomposition.  Other than the presence of the identity operator, which is only for the bulk scalar, all the other boundary decompositions have the displacement operator. In the quantum theory, the displacement operator in a correlation function is defined by
\be
\hat D=\lim_{y\rightarrow 0}T_{yy}(\vec x,y)\,.
\ee
Following the conservation of the bulk energy-momentum tensor, one finds that
\be
\p_y\langle T_{yy}(\tau, \vec x,y)\rangle=0,\quad\Rightarrow\quad \langle T_{yy}\rangle=p(T)\,.
\ee
Furthermore, since the scaling dimensions of the conserved currents are not renormalised, as a result, the displacement operator has the scaling dimension $\Delta_{\hat D}=(d+1)$.  Thus, we have $p(T)=b_{\hat D}T^{d+1}$.
This has an important consequence; given the near-boundary expansion of the thermal one-point function, one can identify the expectation value $b_{\hat D}$ of the displacement operator.

The organization of the paper is as follows: In the section~\ref{Sec.Mellintransform}, we introduce the Mellin transform of the thermal one point function of the scalar and tensor operators. We also obtain an analogue of the Lorentzian inversion formula and the sum rule. In this section, we discuss several properties of the Mellin function that are independent of the model. In the section~\ref{Sec.FreeFieldTh}, we consider the free field theories both massive and massless. Here we compute the Mellin transform of scalar and tensor operators. Finally, in the section~\ref{Sec.O(N)model}, we solve the $O(N)$ model at finite temperature in the presence of the planar boundary and determine the profile of the Hubbard–Stratonovich in some approximation. The analysis is done both numerically and analytically.

\section{Mellin transform and thermal one point function}\label{Sec.Mellintransform}
We consider the BCFT on S$^1\times \mathbb R^d_+$ with a planar boundary at $y=0$. We start with a bulk scalar primary operator $\mathcal O(\vec x, y)$ of scaling dimension $\Delta$. Following the boundary decomposition of the bulk scalar in terms of the boundary scalar operators~\eqref{bulk-boundaryOPE}, the thermal one-point function near the boundary $y\rightarrow0$ has the expansion
\be\label{BOPEofScalar}
\langle\mathcal O(y)\rangle=\frac{1}{(2y)^\Delta}\sum_{\hat\Delta}\m^{\mathcal O}_{\hat{\mathcal O}}b_{\hat{\mathcal O}}(2y)^{\hat\Delta}=\frac{a_{\mathcal O}}{(2y)^\Delta}+...+\frac{\m^{\mathcal O}_{\hat D}b_{\hat D}}{(2y)^{\Delta-(d+1)}}+...\,.
\ee
Here $\hat\Delta$ are the scaling dimensions of the boundary scalar operators and $\langle\hat{\mathcal O}\rangle=b_{\hat{\mathcal O}}$.  
Next, we define a function 
\be
G_{\mathcal O}(y)=(2y)^\Delta\langle O(y)\rangle\,.
\ee
We see that the function $G_{\mathcal O}(y)$ satisfies the asymptotics $G_{\mathcal O}(y)\rightarrow a_{\mathcal O}$ as $y\rightarrow 0$ and $G_{\mathcal O}(y)\rightarrow b_{\mathcal O}(2y)^\Delta $ as $y\rightarrow\infty$. From a bCFT perspective, the thermal one-point function of the bulk primary operators contains information such as the scaling dimensions of the boundary primary operators and their thermal one-point function. This information can be retrieved from the knowledge of the one-point function and then considering the near-boundary expansion. We will follow an alternative approach. In this approach, we map the one-point function to a complex function in $\Delta$ such that the poles and residues are exactly the physical scaling dimensions and the thermal one-point function, respectively, of the boundary operators. This is nothing but the Mellin transformation.
Thus, we consider the Mellin transform of the function, i.e.
\be\label{MellinTransf}
\mathcal M_{\mathcal O}(s)=\int_0^\infty\frac{dy}{y}(2y)^{-s}G_{\mathcal O}(y)\,.
\ee
Inverting the above, we can write down the 
\be
G_{\mathcal O}(y)=\frac{1}{2\pi i}\int_{\g-i\infty}^{\g+i\infty}ds\, y^{s}\mathcal M_{\mathcal O}(s)\,,
\ee
where $\g$ is chosen such that all the poles in $\mathcal M(s)$ appear to the right of the contour and the Mellin function is analytic. 
The pole structures in the Mellin transform can be obtained through analytic continuation. Given the asymptotic behaviour of the function $G_{\mathcal O}(y)$ in the limits $y\rightarrow0$ and $y\rightarrow\infty$, we make the Mellin integral well defined as follows: we split the range of the integration as
\be
\int_0^\infty\rightarrow\int_0^a+\int_a^\infty
\ee
for some real constant $a$, and then analytically continue each of these integrals.
We clearly see that $\mathcal M(s)$ is the meromorphic function with poles at the location of the scaling dimension of the boundary primary operator. Starting from the bulk-boundary OPE expansion, we expect the function $\mathcal M(s)$ to have poles on the right with location at $s=\hat\Delta_k$, i.e.,
\be\label{ResideMellinfunctionScalar}
\mathcal M_{\mathcal O}(s)\sim-\frac{\m^{\mathcal O}_{\hat{\mathcal O}_k}b_{\hat{\mathcal O}_k}}{s-\hat\Delta_k},\quad  \mathcal M_{\mathcal O}(s)\sim\frac{b_{\mathcal O}}{s-\Delta},
\ee
Here, $\hat\Delta_k$ and $a_k$'s are the scaling dimensions and the coefficients that appear in the boundary OPE expansion. The second pole arises because of the asymptotic behaviour of the one-point function near $y\rightarrow\infty$. To see this, consider $u=\frac{1}{y}$, then the contribution to the Mellin function near $u=0$\,,
\be
\mathcal M_{\mathcal O}(s)\sim\frac{1}{2^s}\int_0^\delta\frac{du}{u} u^{s}G(u)= \frac{(2\delta)^{\Delta-s}b_{\mathcal O}}{s-\Delta}\,,
\ee
where $\delta$ is some arbitrary cutoff. Thus, the Mellin transform of the one-point function is a meromorphic function with simple poles at the location of the relevant scaling dimensions~\footnote{ We can gain further insight by looking at the Mellin transform through the boundary state; see~\cite{Diatlyk:2024qpr, Nakayama:2015mva, Gaberdiel:2002my} for a recent, detailed discussion on this topic. We want to mention, however, that the discussion here is speculative and needs more regorous computation. Suppose we have the boundary state $\ket{B(\beta)}$ defined at $y=0$ on S$^1_\beta\times\mathbb R^{d-1}$. We take $y$-direction to be the Euclidean time direction and let $H$ be the Hamiltonian generating the translation along the $ y$-direction; then the thermal one-point function is
\be
\langle\mathcal O(y)\rangle_\beta=\frac{\bra{0(\beta)}\mathcal O(0)e^{-Hy}\ket{B(\beta)}}{\bra{0(\beta)}e^{-Hy}\ket{B(\beta)}}\,.
\ee 
Here $\ket{0(\beta)}$ is the ground state of $H$. As $y$ approaches infinity, the boundary state projected to the ground state $e^{-Hy}\ket{B(\beta)}\rightarrow e^{-Hy}\ket{0(\beta)}$ and the above reduces to a constant
\be
\langle\mathcal O(y)\rangle_\beta\underset{y\rightarrow\infty}{=}\frac{\bra{0(\beta)}\mathcal O(0)\ket{0(\beta)}}{\langle 0(\beta)|0(\beta)\rangle}\,.
\ee
It's important to mention that we are assuming the existence of the boundary state for the given boundary condition. At zero temperature, where the conformal symmetry of the boundary exists, one can construct the boundary state in terms of the Ishibashi state constructed for the scalar primaries. However, at finite temperature, such a construction will not work or is not known as far as our understanding is concerned. 

If we decompose the boundary state in terms of the eigenstates of the Hamiltonian and assuming that the Hamiltonian is non-negative, then
\be
\ket{B(\beta)}=\sum_{n}c_n\ket{E_n(\beta)}\,,
\ee
then we get
\be
\langle\mathcal O(y)\rangle_\beta=\sum_{n}B_n e^{-y(E_n-E_0)}\,,
\ee
where $B_n=c_n\frac{\bra{0(\beta)}\ket{E_n(\beta)}}{\sum_{k}c_k\bra{0(\beta)}\ket{E_k(\beta)}}$. From this expression, we see that the one-point function is analytic and bounded in $y$.}\,.

 Furthermore, the asymptotic form of the function $G(y)=(2y)^\Delta \langle\mathcal O(y)\rangle_\beta$ for large $y$ indicates that it is polynomially bounded for large $y$. Thus, we can extend the integral~\eqref{MellinTransf} to the complex plane and apply the Cauchy residue theorem. Closing the contour in two different ways: the upper and lower right half-planes, and using the fact that $G(y)$ is a real function for real $y$, we obtained an analogue of the Lorentzian inversion formula, 
\be\label{LorentzianInversionForm1}
\boxed{\mathcal M_{\mathcal O}(s)=\frac{1}{\sin\frac{\pi s}{2}}\int_0^\infty \frac{du}{u}(2u)^{-s}\text{Im}\,G_{\mathcal O}(iu)}\,,
\ee
where $\text{Im}\,G_{\mathcal O}(iu)=\frac{1}{2i}\lim_{\epsilon\rightarrow0}(G_{\mathcal O}(\epsilon+iu)-G_{\mathcal O}(\epsilon-iu))$. Here $G_{\mathcal O}(\epsilon-iu)=G_{\mathcal O}(\epsilon+iu)^*$. Some property is worth emphasising here. First we see that the identity operator does not contribute in $\text{Im}\,G_{\mathcal O}(iu)$. Second, the RHS has an apparent pole at $s=2n$. Since $\mathcal M(s)$ has only poles at the scaling dimensions of the primary operators, the residue at the pole  $s=2n$ must vanish, except for the case when there is an operator with scaling dimension $s=2n$. Thus, we obtain a sum rule which is
\be
\lim_{s\rightarrow 2n}\int_0^\infty \frac{du}{u}(2u)^{-s}\text{Im}\,G_{\mathcal O}(iu)=0\,.
\ee
Furthermore, we also note that the Mellin function for the $ yy$-component of the stress tensor, i.e. $T_{yy}$, has a single pole only at $s=d$. However, both residues in~\eqref{ResideMellinfunctionScalar} are equal but opposite in sign; as a result, the resultant $\mathcal M_{T_{yy}}(s)$ identically vanishes.

The displacement operator, generally, appears in the boundary OPE expansion of all the scalar operators as in~\eqref{BOPEofScalar}. The coefficient of the displacement operator in the boundary expansion is fixed using the Ward identity for the broken translational invariance perpendicular to the boundary. It is given as 
\be\label{BoundaryOPED}
\m^{\mathcal O}_{\hat D}=-\frac{\Delta\,a_{\mathcal O}\Gamma(\frac{d+1}{2})}{2\pi^{\frac{d+1}{2}}C_D}\,.
\ee
Here $C_D$ is the constant appearing in the two-point function of the displacement operator which is defined by
\be
\p_\m T^{\m y}=\delta(y)\hat D\,.
\ee
To see this, we use the following conformal correlation functions
\be
\langle \hat D(\vec x)\hat D(\vec 0)\rangle=\frac{C_D}{|\vec x|^{2(d+1)}}\,,\quad\text{and}\quad \langle \mathcal O(\vec 0,y)\hat D(\vec x)\rangle=\m^{\mathcal O}_{\hat D}C_D\frac{(2y)^{(d+1)-\Delta}}{(\vec x^2+y^2)^{d+1}}\,.
\ee
Now, using the conformal Ward identity~\cite{McAvity:1995zd, Billo:2016cpy}
\be
\int d^{d}x\int_0^\infty dy\,\p_\m\langle T_{\m y}(x)\mathcal O(\vec 0,y')\rangle=-\p_{y'}\langle\mathcal O(\vec 0,y')\rangle\,,
\ee
we thus obtain
\be
\p_{y'}\langle\mathcal O(\vec 0,y')\rangle=\int d^{d}x\langle \hat D(\vec x)\mathcal O(\vec 0,y')\rangle=\m^{\mathcal O}_{\hat D}C_D\frac{(2y')^{(d+1)-\Delta}\pi^{\frac{d+1}{2}}}{2^dy^{'2+d}\Gamma(\frac{d+1}{2})}\,.
\ee
The above fixes the boundary OPE coefficient $\m^{\mathcal O}_{\hat D}$.

Thus, we have
\be
\underset{s=d+1}{\text{Res.}}\mathcal M_{\mathcal O}(s)=\frac{\Delta\,a_{\mathcal O}\Gamma(\frac{d+1}{2})}{2\pi^{\frac{d+1}{2}}C_D}b_{\hat D}
\ee

The above construction can be extended to the spinning operators. At finite temperature, the spinning operators can have a non-zero thermal one-point function. Consider a spinning operator $\mathcal O^\ell _{\m_1,...,\m_\ell}$, which is a symmetriex tracelss tensor. Introduing a null vector $z^\m$ satisfying $z^2=0$, we introduce the operator
\be
\mathcal O^\ell(x,z)=\mathcal O^\ell _{\m_1,...,\m_\ell}(\tau,\vec x,y)z^{\m_1}....z^{\m_\ell}
\ee 
which is a homogeneous function in $z$ with degree $\ell$.
In the absence of the boundary and at non-zero temperature, the one-point function is non-zero when all the components of the operator are aligned along the thermal circle. However, in the presence of the boundary, the one-point function will be non-vanishing for the indices parallel to $\tau$ and $y$. Furthermore, if we consider the thermal CFT to be invariant under the reflection $\tau\rightarrow-\tau$, then only the even spin operator has a non-zero one-point function. In contrast, even if the theory is invariant under the reflection symmetry, the presence of the boundary permits the one-point function to be non-vanishing independent of the odd and even spin.

Let $n^\m$ and $e^\m$ are the vectors along $y$ and $\tau$-direction. Then, we see that the thermal one point function $\langle\mathcal O^\ell(x,z)\rangle_\beta$ will be a polynomial in $(z\cdot e)$ and $(z\cdot n)$. Furthermore, using the boundary rotational invariance, the boundary OPE expansion consists of all the operators up to and including the spin $\ell$-operator. Based on this, one could write down the one-point function as
\be
\langle\mathcal O^\ell(x,z)\rangle=\frac{1}{y^{\Delta_\ell}}\sum_{k=0}^\ell f_k(y)(z\cdot n)^{\ell-k}(z\cdot e)^k\,.
\ee
Note that $k$ is not the spin here.
Now, the one-point function of a boundary spin operator can be written in terms of the Gegenbauer polynomial. This expresses the one-point function of the bulk operator as an expansion in terms of the Gegenbauer polynomial.
For a boundary primary operator of spin $j$, the thermal one-point function is
\be
\langle\hat{\mathcal O} ^{\hat\m_1,...,\hat\m_j}(\tau,\vec x)\rangle=b_{\hat{\mathcal O}^j}(e^{\hat\m_1}..e^{\hat\m_j}-\text{traces})\,.
\ee
Let $\hat z\,(=z-(z\cdot n)n)$ be the boundary component of the polarization vector; then we have the relation
\be
\frac{1}{|\hat z|^j}\hat z_{\hat\m_1}....\hat z_{\hat\m_j}(e^{\hat\m_1}...e^{\hat\m_j}-\text{traces})=\frac{j!}{2^j(\frac{d-2}{2})_j}C^{(\frac{d-2}{2})}_j(\xi)\,.
\ee
In the above, we have used $(\hat z)^2=-(z\cdot n)^2$ and $\xi=\frac{\hat z\cdot e}{|\hat z|}=-i\frac{\hat z\cdot e}{(z\cdot n)}=-i\frac{ z\cdot e}{(z\cdot n)}=\cos\theta$. 
Furthermore, we will assume the symmetry under the transformation $\tau\rightarrow-\tau$. In this case, as we will explain below, only the even-spin boundary primary operators contribute to the boundary OPE expansion. Thus, we can write
\be\label{Oell(x,z)}
\langle\mathcal O^\ell(x,z)\rangle=(z\cdot n)^\ell\frac{1}{(2y)^{\Delta_{\mathcal O^\ell}}}\sum_{j=even,j\leq \ell}\frac{(i)^jj!}{2^j(\frac{d-2}{2})_j}C^{(\frac{d-2}{2})}_j(\cos\theta)\mathcal G_{j,\mathcal O}(y)\,.
\ee
As we see from the RHS of the above equation, the sum contains even and odd powers of $\cos\theta=\xi$. Under the reflection $\tau\rightarrow-\tau$, the variable $\xi$ transforms as $\xi\rightarrow-\xi$. As a result, the Gegenbauer polynomial for a given spin $j$ picks up $(-1)^j$ under the reflection transformation. In the reflection-symmetric theory, the one-point function of an ordinary tensor operator is invariant, which implies that the RHS of the above sum must contain only even-spin boundary primary operators.

Now, we write~\eqref{Oell(x,z)} as
\be
\langle\mathcal O^\ell(x,z)\rangle=(z\cdot n)^\ell\frac{1}{(2y)^{\Delta_{\mathcal O^\ell}}}G_{\mathcal O^\ell}(y,z)\,,
\ee
and construct the Mellin function. Using the boundary OPE expansion, we can express the Mellin function as an expansion in terms of the Gegenbauer polynomial as
\be
\mathcal M_{\mathcal O^\ell}(s,\theta)=\int_0^\infty\frac{dy}{y}(2y)^{-s}G_{\mathcal O^\ell}(y,z)=\sum_{j=even,j\leq \ell}\frac{(i)^jj!}{2^j(\frac{d-2}{2})_j}C^{(\frac{d-2}{2})}_j(\cos\theta)\hat{\mathcal M}(j,s)
\ee
Further, using the orthogonality property of the Gegenbauer polynomial, we can invert the above relation as
\be\label{InversionRelSpinningOp}
\hat{\mathcal M}(j,s)=\frac{\Gamma(\frac{d-2}{2})\Gamma(j+\frac{d}{2})}{\pi\, i^j\,2^{3-d-j}\Gamma(j+d-2)}\int_{-1}^1 d\xi\,(1-\xi^2)^{\frac{d-3}{2}} C^{(\frac{d-2}{2})}_j(\xi)\mathcal M_{\mathcal O^\ell}(s,\xi)\,.
\ee
Now, we discuss the poles in the Mellin function $\mathcal M_{\mathcal O^\ell}(s,\theta)$. The Mellin function $\mathcal M_{\mathcal O^\ell}(s,\theta)$ will have the poles at the scaling dimensions of the boundary primary operators. Thus, a boundary primary operator of spin $j$, dimension $\Delta_{k}$, and the thermal expectation value $b_{jk}$ contributes a pole in the Mellin function as
\be
\mathcal M_{\mathcal O^\ell}(s,\theta)\sim-\frac{\m^{\mathcal O^\ell}_{jk} b_{jk}}{s-\hat\Delta_k}\frac{(i)^jj!}{2^j(\frac{d-2}{2})_j}C^{(\frac{d-2}{2})}_j(\cos\theta)\,.
\ee
In fact, we note that two operators with different spin but having the same scaling dimension will contribute to the residue at the same pole. As a result, looking at the poles of the Mellin function, we can not differentiate between the contributions of two operators of different spin and the same scaling dimension.
Also, note that, for large $y$, we expect
\be
\langle\mathcal O^\ell(x,z)\rangle=(z\cdot e)^\ell a_{\mathcal O^\ell}=(i\xi)^\ell (z\cdot n)^\ell a_{\mathcal O^\ell}\,.
\ee
As we have mentioned above, in a reflection symmetric theory, the bulk one-point function is non-vanishing only for $\ell=even$.
This tells us that the Mellin function for the even spin bulk operator must also have the following pole
\be\label{bulkPoleSpinningOp}
\mathcal M_{\mathcal O^\ell}(s,\theta)\sim\frac{(i\xi)^\ell a_{\mathcal O^\ell}}{s-\Delta_{\mathcal O^\ell}}\,.
\ee
Now, we discuss the poles in the boundary Mellin function $\hat{\mathcal M}(j,s)$. It is not difficult to see that the Mellin function $\hat{\mathcal M}(j,s)$ is an analogue of the spectral function $\hat a(\hat\Delta,j)$ introduced in~\cite{Iliesiu:2018fao}. The function has simple poles as a complex function of $s$, and the location of the poles determines the scaling dimension $\hat\Delta^j_k$ of boundary primary operators of spin $j$, i.e.
\be
\hat{\mathcal M}(j,s)\sim -\frac{a^\ell_{jk}}{s-\hat\Delta_{jk}}\,.
\ee
Furthermore, following the equations~\eqref{InversionRelSpinningOp} and~\eqref{bulkPoleSpinningOp}, we see that the boundary Mellin function for each spin $j$ has a simple pole at the bulk scaling dimension $\Delta_{\mathcal O^\ell}$, i.e.
\bea\label{EachchannelPole}
\hat{\mathcal M}(j,s)&\sim&\Big(\frac{i}{2}\Big)^{\ell-j}\frac{a_{\mathcal O^\ell}}{s-\Delta_{\mathcal O^\ell}}\frac{\ell!\,\Gamma(j+\frac{d}{2})}{(\frac{\ell-j}{2})!\,j!\,\Gamma(j+\frac{d}{2}+\frac{\ell-j}{2})}=\frac{\kappa^\ell_j a_{\mathcal O^\ell}}{s-\Delta_{\mathcal O^\ell}}\,.
\eea
Following the same procedure as outlined near~\eqref{LorentzianInversionForm1}, we obtain the Lorentzian inversion formula for the tensor operators. Since the Mellin transform of the one-point function is expressed in terms of the Mellin transform of the boundary spin $j$-operators, one can start with the Lorentzian formula for the boundary spin operator:
\be
\hat{\mathcal M}(j,s)=\frac{1}{\sin\frac{\pi s}{2}}\int_0^\infty\frac{du}{u}(2u)^{-s}\text{Im}\,\mathcal G_{j,\mathcal O}(\epsilon+iu)\,.
\ee 
In terms of the above, the Lorentzian formula for the spinor operator is
\be
\boxed{\mathcal M_{\mathcal O^\ell}(s,\theta)=\frac{1}{\sin\frac{\pi s}{2}}\sum_{j=even,j\leq \ell}P_j(\theta)\int_0^\infty\frac{du}{u}(2u)^{-s}\text{Im}\,\mathcal G_{j,\mathcal O}(\epsilon+iu)}\,,
\ee
where
\be
P_j(\theta)=\frac{(i)^jj!}{2^j(\frac{d-2}{2})_j}C^{(\frac{d-2}{2})}_j(\cos\theta)
\ee
We also arrive at the sum rule that when no bulk and boundary spin-$j$ operator has the dimension $2m$ where $m\in\mathbb Z_{\neq0}$, then the residue must vanish, i.e. 
\be
\int_0^\infty\frac{du}{u}(2u)^{-2m}\text{Im}\,\mathcal G_{j,\mathcal O}(\epsilon+iu)=0\,.
\ee
A few more properties are worth mentioning here. First, we note that for every conserved spin $\ell$ current $J^{\m_1....\m_\ell}$ with the scaling dimension $\Delta_J=(d+1)-2+\ell$, we have the Ward identity for the thermal one-point function
\be
\p_y\langle J^{y\m_2....\m_\ell}\rangle=0\,.
\ee
In other words, whenever one of the components is normal to the boundary, the one-point function is independent of $y$. This implies that the boundary OPE expansion of $J(y,z)$ is highly constrained. All the boundary primary operators with the spin $j<\ell$ that contribute to the boundary expansion must have the same scaling dimension as $\Delta_j=(d+1)-2+\ell$, as also discussed in~\cite{Herzog:2017xha}. Therefore, for $j<\ell$ we must have
\be\label{boundaryContjlessl.1}
\mathcal G_{j,J}(y)=\m^\ell_{j}\hat b_{j} (2y)^{\Delta_J}\,.
\ee
Following the prescription we are using to construct the Mellin function, i.e. splitting the integral and analytically continuing each part, we arrived at
\be
\hat{\mathcal M}(j,s)=0,\qquad\text{for}\,\, j<\ell\,.
\ee
The above equation tells us that all the non-trivial part in the Mellin transform for the spin $\ell$ conserved current comes from the boundary symmetric traceless tensor of spin $\ell$. Furthermore, using~\eqref{EachchannelPole}, for each spin $j$ the corresponding boundary Mellin function must have a simple pole at the bulk scaling dimension; we find that
\be\label{boundaryContjlessl.2}
\m^\ell_{j}\hat b_{j} =\kappa^\ell_j a_{J}\,,
\ee
where $a_J$ is the bulk thermal one-point function of the conserved current defined as
\be
\langle J^{\m_1...\m_\ell}\rangle=a_J(e^{\m_1}...e^{\m_\ell}-\text{traces})\,.
\ee
Now, let's discuss the thermal one-point function of the conserved stress tensor. 
In this case, we have~\eqref{Oell(x,z)}
\be
\langle T(x,z)\rangle=\frac{(z\cdot n)^2}{(2y)^{d+1}}\Big(\mathcal G_{0,T}(y)-\frac{1}{d}(d\xi^2-1)\mathcal G_{2,T}(y)\Big)\,.
\ee
Here, we have used that only even spins appear in the boundary expansion. As we discussed above, the spin-0 boundary operator has the dimension $\hat\Delta=d+1$. 
Now, if we use the convention that the one-point function of the bulk stress tensor (i.e. without the boundary) is
\be
\langle T^{\m\n}\rangle=b_T(e^{\m}e^{\n}-\frac{\delta^{\m\n}}{d+1})=-(d+1)P(e^{\m}e^{\n}-\frac{\delta^{\m\n}}{d+1})\,,
\ee
where $\langle T^{yy}\rangle=P$, then following~\eqref{boundaryContjlessl.1} and~\eqref{boundaryContjlessl.2} we obtain
\be
\mathcal G_{0,T}(y)=(2y)^{d+1}\frac{d+1}{d}P\,.
\ee
Further, if we assume that the only boundary scalar operator with the dimension $(d+1)$ that appears in the stress tensor boundary expansion is the displacement operator,
then $b_{\hat D}=\langle\hat D\rangle=P=\frac{b_T}{d+1}$.

\section{Free field theory}\label{Sec.FreeFieldTh}
\subsection{Massless scalar field theory at finite temperature}
Let us consider the free field theory in the 4-dimensional bulk, i.e., $d=3$. We start with the massless scalar field with scaling dimension $\Delta_\phi=1$. 
Then, we have
\be
\langle\phi(x)\phi(x')\rangle_{\eta}=\sum_{n\in\mathbb Z}\Big[\frac{1}{[(\tau-n)^2+(\vec x-\vec x')^2+(y-y')^2]}+\eta \frac{1}{[(\tau-n)^2+(\vec x-\vec x')^2+(y+y')^2]\Big]}\Big]\,.
\ee
Here $\eta=+1$ and $-1$ for the Neumann and Dirichlet boundary conditions, respectively. 
Now we compute the expectation of $\phi^2(\tau,\vec x,y)$, then we get
\be
\langle\phi^2(\tau,\vec x,y)\rangle_{\eta}=\lim_{2\rightarrow 1}\langle\phi(\tau,\vec x_1,y_1)\phi(0,\vec x_2,y_2)\rangle_{\eta}-\text{divergent term}\,.
\ee
which gives
\be
\langle\phi^2(\tau,\vec x,y)\rangle_{\eta}=\eta\frac{1}{(2y)^{2}}+2\zeta(2)+2\eta\sum_{n=1}^\infty\frac{1}{(n^2+4y^2)}\,.
\ee
Thus, we have the required function for the Mellin transformation which is
\be
G_{\phi^2,\eta}^{\text{free}}(y)=(2y)^2\langle\phi^2(\tau,\vec x,y)\rangle_{\eta}=\eta+2(2y)^2\zeta(2)+2\eta\sum_{n=1}^\infty\frac{(2y)^2}{(n^2+4y^2)}\,.
\ee
Extending the above function to complex plane and calculating the imaginary part, we obatain
\be
\text{Im}G_{\phi^2,\eta}^{\text{free}}(iu)=\lim_{\epsilon\rightarrow 0}2\eta\sum_{n=1}^\infty\frac{1}{2i}\Big[\frac{(\epsilon+iu)^2}{(\frac{n^2}{4}+(\epsilon+iu)^2)}-\frac{(\epsilon-iu)^2}{(\frac{n^2}{4}+(\epsilon-iu)^2)}\Big]\,.
\ee
Next, the Mellin transform is
\bea
\mathcal M^{\text{free}}_{\phi^2}(s)&=&-\frac{\eta}{i\sin\frac{\pi s}{2}}\lim_{\epsilon\rightarrow 0}\sum_{n=1}^\infty\frac{n^2}{4}\int_0^\infty \frac{du}{u}(2u)^{-s}\Big[\frac{1}{(n^2+4(\epsilon+iu)^2)}-\frac{1}{(n^2+4(\epsilon-iu)^2)}\Big]\,,\nn\\
&=&\frac{\eta}{i\sin\frac{\pi s}{2}}\lim_{\epsilon\rightarrow 0}\sum_{n=1}^\infty\frac{n^2}{4}\int_0^\infty \frac{du}{u}(2u)^{-s}\frac{1}{u+\frac{n}{2}}\Big[\frac{1}{u-\frac{n}{2}-i\epsilon}-\frac{1}{u-\frac{n}{2}+i\epsilon}\Big]\,,\nn\\
&=&\frac{\eta}{i\sin\frac{\pi s}{2}}\sum_{n=1}^\infty\frac{n^2}{4}\int_0^\infty \frac{du}{u}(2u)^{-s}\frac{1}{u+\frac{n}{2}}\Big[2i\pi\delta(u-\frac{n}{2})\Big]\,.\nn\\
&=&\eta\frac{\pi\zeta(s)}{\sin\frac{\pi s}{2}}\,.
\eea
In the above we have used the identity
\be
\lim_{\epsilon\rightarrow 0}\frac{1}{x\pm i\epsilon}=PV(\frac{1}{x})\mp i\pi\delta(x)\,.
\ee
We see that the function $\mathcal M(s)$ has the poles at $s=2n$ with $n\neq0$. The residue at the pole is $(-1)^n2\eta\zeta(2n)$.

Next, we analyse the generalized free field theories. Suppose we have a scalar field of dimension $\Delta_\phi$. Then the thermal one-point function is
\be
\langle\phi^2\rangle_\beta=\eta\frac{1}{(2y)^{2\Delta_\phi}}+2\zeta(2)+2\eta\sum_{n=1}^\infty\frac{1}{(n^2+4y^2)^{\Delta_\phi}}\,.
\ee
Then, we obtain the required function. Extending the function to the complex plane and computing the imaginary part, we obtain
\begin{align}
\text{Im}G_{\phi^2}^{\text{g.free}}(iu)&=\lim_{\epsilon\rightarrow 0}2\eta\sum_{n=1}^\infty\frac{1}{2i}\Big[\frac{(\epsilon+iu)^{2\Delta_\phi}}{(\frac{n^2}{4}+(\epsilon+iu)^{2})^{\Delta_\phi}}-\frac{(\epsilon-iu)^{2\Delta_\phi}}{(\frac{n^2}{4}+(\epsilon-iu)^{2})^{\Delta_\phi}}\Big]\nn\\
&\qquad\qquad\qquad+2^{2\Delta_\phi+1}\zeta(2)u^{2\Delta_\phi}\sin(\pi\Delta_\phi)\,,\nn\\
&=\lim_{\epsilon\rightarrow 0}2\eta\sum_{n=1}^\infty\frac{1}{2i}\Big[\frac{\rho^{2\Delta_\phi}}{(\rho+\frac{in}{2}e^{-i\theta})^{\Delta_\phi}(\rho-\frac{in}{2}e^{-i\theta})^{\Delta_\phi}}-\frac{\rho^{2\Delta_\phi}}{(\rho+\frac{in}{2}e^{i\theta})^{\Delta_\phi}(\rho-\frac{in}{2}e^{i\theta})^{\Delta_\phi}}\Big]\nn\\
&\qquad\qquad\qquad+2^{2\Delta_\phi+1}\zeta(2)u^{2\Delta_\phi}\sin(\pi\Delta_\phi)\,.
\end{align}
Here $\theta=\frac{\pi}{2}-\epsilon$. Then we have
\begin{align}
\mathcal M^{\text{g.free}}_{\phi^2}(s)&=\frac{1}{\sin\frac{\pi s}{2}}\int_0^\infty \frac{du}{u}(2u)^{-s}\text{Im}\,G_{\mathcal O}(iu)\,,\nn\\
&=\frac{1}{\sin\frac{\pi s}{2}}\lim_{\epsilon\rightarrow 0}2\eta\sum_{n=1}^\infty\frac{2^{-s}}{2i}\int_0^\infty d\rho\,\frac{\rho^{2\Delta_\phi-s-1}}{(\rho+\frac{n}{2})^{\Delta_\phi}}\Big[\frac{1}{(\rho-\frac{n}{2}-i\epsilon)^{\Delta_\phi}}-\frac{1}{(\rho-\frac{n}{2}+i\epsilon)^{\Delta_\phi}}\Big]\,,\nn\\
&=-\frac{2\pi(-1)^{\Delta_\phi}}{(\Delta_\phi-1)!}\frac{1}{\sin\frac{\pi s}{2}}\eta\sum_{n=1}^\infty 2^{-s}\int_0^\infty d\rho\,\frac{\rho^{2\Delta_\phi-s-1}}{(\rho+\frac{n}{2})^{\Delta_\phi}}\delta^{\Delta_\phi-1}(\rho-\frac{n}{2})\,,\nn\\
&=-\frac{2\pi(-1)^{\Delta_\phi}}{(\Delta_\phi-1)!}\frac{1}{\sin\frac{\pi s}{2}}\eta\sum_{n=1}^\infty 2^{-s}\frac{(-1)^{\Delta_\phi-1}}{2\pi}(\frac{2}{n})^{s}\Gamma(\Delta_\phi-\frac{s}{2})\Gamma(\frac{s}{2})\sin\frac{\pi s}{2}\,,\nn\\
&=\eta(-1)^{2\Delta_\phi}\zeta(s)\frac{\Gamma(\Delta_\phi-\frac{s}{2})\Gamma(\frac{s}{2})}{\Gamma(\Delta_\phi)}\,.
\end{align}
\subsection{Massive scalar field theory at finite temperature}
In this section, we consider a free massive scalar field theory in $(d+1)$-dimensions at finite temperature in the presence of the planar boundary. To compute the one-point function of the operator $\phi^2(x)$, we start with the Green's function at finite temperature, which is
\be
G(\tau,\vec x)=\frac{1}{(2\pi)^\frac{d+1}{2}}\sum_{n\in\mathbb Z}\Big(\frac{m_{th}}{|X_n|}\Big)^{\frac{d-1}{2}}K_{\frac{d-1}{2}}(m_{th}|X_n|)\,.
\ee
Here $X_n=(\tau-n,\vec x)$. In the presence of the boundary at $y=0$, we have the Green's function with Neumann and Dirichlet boundary conditions
\be
G_\p(\tau,\vec x)=\frac{1}{(2\pi)^\frac{d+1}{2}}\sum_{n\in\mathbb Z}\Big[\Big(\frac{m_{th}}{|X_n|}\Big)^{\frac{d-1}{2}}K_{\frac{d-1}{2}}(m_{th}|X_n|)+\eta\Big(\frac{m_{th}}{|\tilde X_n|}\Big)^{\frac{d-1}{2}}K_{\frac{d-1}{2}}(m_{th}|\tilde X_n|)\Big]\,.
\ee
Here $X_n=(\tau-n,\vec x,y_1-y_2)$ and $\tilde X_n=(\tau-n,\vec x,y_1+y_2)$. And $\eta=\pm1$ for the Neumann and  Dirichlet boundary conditions, respectively. Then, the one-point function of $\phi^2$ is obtained from the Green's function by subtracting the divergent term, and we get
\be
\langle\phi^2(x)\rangle=\frac{2}{(2\pi)^\frac{d+1}{2}}\sum^\infty_{n=1}\Big(\frac{m_{th}}{n}\Big)^{\frac{d-1}{2}}K_{\frac{d-1}{2}}(m_{th}n)+\frac{\eta}{(2\pi)^\frac{d+1}{2}}\sum_{n\in\mathbb Z}\Big(\frac{m_{th}}{\sqrt{n^2+4y^2}}\Big)^{\frac{d-1}{2}}K_{\frac{d-1}{2}}(m_{th}\sqrt{n^2+4y^2})\,.
\ee
Next, we can compute the Mellin transform~\eqref{MellinTransf}. For this, we need
\bea
G^{mas.}_{\phi^2}(y)&=&(2y)^{d-1}\frac{2}{(2\pi)^\frac{d+1}{2}}\sum^\infty_{n=1}\Big(\frac{m_{th}}{n}\Big)^{\frac{d-1}{2}}K_{\frac{d-1}{2}}(m_{th}n)\nn\\
&&+(2y)^{d-1}\frac{\eta}{(2\pi)^\frac{d+1}{2}}\sum_{n\in\mathbb Z}\Big(\frac{m_{th}}{\sqrt{n^2+4y^2}}\Big)^{\frac{d-1}{2}}K_{\frac{d-1}{2}}(m_{th}\sqrt{n^2+4y^2})\,.
\eea
Then the Mellin transform is
\be
\mathcal M^{mas.}_{\phi^2}(s)=\frac{1}{\sin\frac{\pi s}{2}}\int_0^\infty \frac{du}{u}(2u)^{-s}\text{Im}\,G^{mas.}_{\phi^2}(iu)\,.\nn\\
\ee
We will perform the integration term by term. The first term is polynomial in $u$. Therefore, we will split the Mellin integral and perform the analytic continuation to each integral, i.e.
\be
\int_0^\infty \frac{du}{u}(2u)^{-s}u^{d-1}=\int_0^1 \frac{du}{u}(2u)^{-s}u^{d-1}+\int_1^\infty\frac{du}{u}(2u)^{-s}u^{d-1}\,.
\ee
Each of the above integrals is defined for a different domain of $s$. We then analytically continue each of the above integrals. With this prescription, the resultant analytically continued result vanishes. Next, we consider the Mellin transform of the $n=0$ term in the summation, which is
\be
\frac{1}{\sin\frac{\pi s}{2}}\int_0^\infty \frac{du}{u}u^{-s}\text{Im}\Big((m_{th}y)^{\frac{d-1}{2}}\frac{\eta}{(2\pi)^{\frac{d+1}{2}}}K_{\frac{d-1}{2}}(m_{th}y)\Big)_{y=iu+\epsilon}\,.
\ee
The imaginary part is computed as
\begin{align}
\text{Im}\Big((y)^{\frac{d-1}{2}}K_{\frac{d-1}{2}}(m_{th}y)\Big)_{y=iu+\epsilon}&=\frac{1}{2i}\Big[(\epsilon+iu)^{\frac{d-1}{2}}K_{\frac{d-1}{2}}(m_{th}(\epsilon+iu))-(\epsilon-iu)^{\frac{d-1}{2}}K_{\frac{d-1}{2}}(m_{th}(\epsilon-iu))\Big]\,,\nn\\
&=u^{\frac{d-1}{2}}\frac{\pi}{4}\Big(e^{i\pi\frac{d-1}{2}}H^{(1)}_{\frac{d-1}{2}}(-mu)+e^{-i\pi\frac{d-1}{2}}H^{(2)}_{\frac{d-1}{2}}(-mu)\Big)\,,\nn\\
&=-\frac{\pi}{2}u^{\frac{d-1}{2}}J_{\frac{d-1}{2}}(mu)\,.
\end{align}
Thus, we get
\be
\frac{1}{\sin\frac{\pi s}{2}}\int_0^\infty \frac{du}{u}u^{-s}\text{Im}\Big((m_{th}y)^{\frac{d-1}{2}}\frac{\eta}{(2\pi)^{\frac{d+1}{2}}}K_{\frac{d-1}{2}}(m_{th}y)\Big)_{y=iu+\epsilon}=\eta\frac{m_{th}^s}{(2\pi)^\frac{d+1}{2}}2^{\frac{d-1}{2}-s-2}\Gamma(\frac{d-1-s}{2})\Gamma(-\frac{s}{2})\,.
\ee
Next, we consider the rest of the terms with $n\neq 0$. The integral we need to evaluate is
\begin{align}
\frac{1}{\sin\frac{\pi s}{2}}\int_0^\infty \frac{du}{u}u^{-s}\text{Im}\Big((m_{th}y)^{\frac{d-1}{2}}\frac{\eta}{(2\pi)^{\frac{d+1}{2}}}(\frac{m_{th}}{\sqrt{n^2+y^2}})^{\frac{d-1}{2}}K_{\frac{d-1}{2}}(m_{th}\sqrt{n^2+y^2})\Big)_{y=iu+\epsilon}\,.
\end{align}
In order to compute this, we use the identity
\be
(\frac{m_{th}}{\sqrt{n^2+y^2}})^{\nu}K_{\nu}(m_{th}\sqrt{n^2+y^2})=2^{\nu-1}\int_0^\infty\frac{dt}{t^{1-\nu}}e^{-(n^2+y^2)t-\frac{m_{th}^2}{4t}}
\ee
then we first perform the integration over $u$ and then $t$, we obtain
\begin{align}
&\frac{1}{\sin\frac{\pi s}{2}}\int_0^\infty \frac{du}{u}u^{-s}\text{Im}\Big((m_{th}y)^{\frac{d-1}{2}}\frac{\eta}{(2\pi)^{\frac{d+1}{2}}}(\frac{m_{th}}{\sqrt{n^2+y^2}})^{\frac{d-1}{2}}K_{\frac{d-1}{2}}(m_{th}\sqrt{n^2+y^2})\Big)_{y=iu+\epsilon}=\nn\\
&\qquad\qquad\qquad\qquad\qquad\qquad=\frac{\eta}{(2\pi)^\frac{d+1}{2}}2^{\frac{d-1-s}{2}-1}\Gamma(\frac{d-1-s}{2})(\frac{m_{th}}{|n|})^{\frac{s}{2}}K_{\frac{s}{2}}(m_{th}|n|)
\end{align}
Thus, the complete Mellin transform for the one-point function is
\be
\mathcal M^{mas.}_{\phi^2}(s)=\frac{\eta m_{th}^\frac{s}{2}}{\pi^\frac{d+1}{2}}\Gamma(\frac{d-1-s}{2})\Big(\frac{m_{th}^\frac{s}{2}}{2^{s+3}}\Gamma(-\frac{s}{2})+\frac{1}{2^{\frac{s}{2}+1}}\sum_{n=1}^\infty\frac{1}{n^\frac{s}{2}}K_{\frac{s}{2}}(m_{th}n)\Big)\,.
\ee
Since the Bessel function is an entire function, poles in $\mathcal M^{mas.}_{\phi^2}(s)$ appear from the gamma factors $\Gamma(\frac{d-1-s}{2})$ and $\Gamma(-\frac{s}{2})$. Note that the massive scalar field theory is not conformal and, therefore, poles in the Mellin function should not be interpreted as the scaling dimensions of the boundary primary operators.

Now, let us discuss the case of $d=2$, i.e. the bulk is 3-dimensional. In this case, we have
\begin{align}
\mathcal M^{mas.}_{\phi^2}(s)&=\frac{\eta m_{th}^\frac{s}{2}}{\pi^2}\Gamma(\frac{1-s}{2})\Big(\frac{m_{th}^\frac{s}{2}}{2^{s+3}}\Gamma(-\frac{s}{2})+\frac{1}{2^{\frac{s}{2}+1}}\sum_{n=1}^\infty\frac{1}{n^\frac{s}{2}}K_{\frac{s}{2}}(m_{th}n)\Big)\,,\nn\\
&=\frac{\eta}{2\pi^2}\Big(\frac{m_{th}^s}{2}\sqrt{\pi}\Gamma(-s)+\frac{m_{th}^\frac{s}{2}}{2^{\frac{s}{2}}}\Gamma(\frac{1-s}{2})\sum_{n=1}^\infty\frac{1}{n^{\frac{s}{2}}}K_{\frac{s}{2}}(m_{th}n)\Big)\,.
\end{align}
The location of the poles are $s=n$ and $s=1+2k$, where $n,k\in\mathbb Z_{\geq0}$.
 
An important example of the finite temperature scalar field theory is the $O(N)$-model in $d=3$. At $N=\infty$, and at the Wilson-Fisher fixed point, the scalar propagator develops a thermal mass $m_{th}$ whose value is fixed by the gap equation. As shown in~\cite{Petkou:2018ynm}, a similar gap equation can be obtained by requiring the vanishing of the residue at the specific pole in the Mellin function. In the large $N$ limit, the $\phi^2$ operator has the dimension $\Delta=1+\mathcal O(\frac{1}{N})$. So, if we require the absence of the $\phi^2$ operator in the Mellin transform, then the residue at the pole $s=1$ must vanish. This gives a condition on $m_{th}$ which is
\be
m_{th}+2\ln(1-e^{-m_{th}})=0\,.
\ee
The solution of the above equation is $m_{th}=\ln\frac{3+\sqrt{5}}{2}$, which is the famous expression for the thermal mass in the $O(N)$-model.

\section{Interacting $O(N)$-model at finite temperature}\label{Sec.O(N)model}
In this section, we discuss the effect of finite temperature and a planar boundary in the interacting bulk $O(N)$-CFT in $ d=3$ dimensions. The action for the bulk $O(N)$-theory on S$^1_\beta\times\mathbb R^{2}_+$ is
\be
S=\int d\tau d^2x\Big[\frac{1}{2}(\p_\m\phi)^2+\frac{1}{2}\sigma(\phi^T\phi-\frac{N}{g})-\frac{N}{4\lambda}\sigma^2\Big]\,.
\ee
Here $\sigma$ is the Hubbard-Stratnovich field and $\phi^T=(\phi_1,....,\phi_N)$. Integrating out the $\phi$-field, we obtain the effective action $e^{-NS_{eff}[\sigma]}$ for the $\sigma$-field which is
\be
S_{eff}[\sigma]=\frac{1}{2}\text{Tr}\ln(-\p^2+\sigma)-\int d\tau d^2x\Big(\frac{1}{4\lambda}\sigma^2+\frac{1}{2g}\sigma\Big)\,.
\ee
The large $N$-saddle point is obtained by solving the gap equation
\be
G_\sigma(x,x)=\frac{1}{g}+\frac{1}{\lambda}\sigma(x)\,,
\ee
where the Green's function solves the equation
\be
(-\p^2+\sigma(x))G(x,x')=\delta^3(x-x')\,.
\ee
If we fine-tune the coupling $g$ to the critical value $g_c(\Lambda)$ corresponding to the zero-temperature critical massless and homogeneous theory, then the gap equation can be written as
\be
G_{ren}(x,x)=\frac{1}{\lambda}\sigma(x)\,,
\ee
where $G_{ren}(x,x)=\lim_{\Lambda\rightarrow\infty}(G_\sigma(x,x)-G_{\Lambda,cr}(x,x))$. Further, at the IR Wilson-Fisher fixed point, the gap equation reduces to
\be\label{GapEq}
G_{ren}(x,x)=0\,.
\ee

Our goal is to solve the above equation at finite temperature. The solution of the gap equation determines the profile of the Hubbard–Stratonovich field $\sigma(y)$, and we will be interested in the near-boundary expansion of the solution. Before attempting to solve the gap equation at finite temperature, we discuss the $T=0$ case. 
\subsection{$T=0$ analysis}
The $\sigma$-field has the dimension $2+\mathcal O(\frac{1}{N})$. Therefore, in the large $N$ and for $T=0$, we expect the profile of the $\sigma$-field to be
\be
\sigma(y)=-\frac{\sigma_0}{(2y)^2}\,.
\ee
The constant $\sigma_0$ needs to be determined by solving the gap equation. To calculate this, we construct the Green's function. First, we obtain the solution of the differential equation in momentum space
\be
(-\p_y^2+\vec k^2-\frac{\sigma_0}{4y^2})u_k(y)=0\,,
\ee 
where
\be
u(\vec x,y)=\int\frac{d^2k}{(2\pi)^2}u_{\vec k}(y)e^{i\vec k\cdot\vec x}\,.
\ee
The most general solution is
\be
u_k(y)=\sqrt{y}\Big(AI_\alpha(|\vec k|y)+B K_\alpha(|\vec k|y)\Big)\,,
\ee
where $\alpha^2=\frac{{1-\sigma_0}}{4}$. In terms of these solutions, we can construct the Green's function $G(x,x')=\int\frac{d^2k}{(2\pi)^2}e^{i\vec k\cdot(\vec x-\vec x')}g_k(y,y')$. In fact, one can also obtain the Green's function by mapping the flat space Green's function to the AdS$_3$ Green's function~\footnote{ We note that the flat half space $\mathbb R^3_+$ is conformally equivalent to AdS$_3$ in the Poincar{\'e} patch~\cite{Giombi:2020rmc}. Thus, if we define $G(\vec x,y,\vec x',y')=\frac{1}{\sqrt{yy'}}G_{AdS}(\vec x,y,\vec x',y')$, then we obtain the Green's function equation in AdS$_3$ as
\be
(-\nabla^2_{AdS}+m_{AdS}^2)G_{AdS}(\vec x,y,\vec x',y')=y^3\delta^2(\vec x-\vec x')\delta(y-y')\,.
\ee
Here $m_{AdS}^2=-\frac{\sigma_0}{4}-\frac{3}{4}$. The planar boundary at $y=0$ is mapped to the conformal boundary in the Poincar{\'e} patch of the AdS$_3$.  Solving the above differential equation, we obtain the Green's function in the position space which is 
\be
G_{AdS}(\vec x,y,\vec x',y')=\frac{1}{4\pi\sinh\rho}e^{-(\delta-1)\rho}\,,
\ee
where $\delta$ is the solution of the equation $\delta(\delta-2)=m_{AdS}^2$ and $\rho$ is the geodesic distance given by
\be
\cosh\rho=\frac{y^2+y'^2+|\vec x-\vec x'|^2}{2yy'}\,.
\ee}. 

A priori, $\sigma_0$ is arbitrary and needs to be fixed from the gap equation. However, as we have shown in the footnote, the half-space calculation can be mapped to AdS in Poincar{\'e} coordinates. The problem becomes equivalent to solving the Green's function for a massive scalar field with mass $m_{AdS}^2=-\frac{3}{4}-\frac{\sigma_0}{4}$. In AdS, we have a BF bound: $m_{AdS}^2\geq -1$, which translates to the inequality $\sigma_0\leq 1$.  We are not aware of any such bound on the OPE coefficient for the $O(N)$-model in the presence of a planar boundary. As we see later, the gap equation exactly determines the parameter $\sigma_0$ that saturates the inequality.

The mode $I_\alpha(|\vec k|y)$ is regular at the wall for $\alpha\geq0$ and the mode $K_\alpha(|\vec k|y)$ decays exponentially for $y\rightarrow\infty$. Near the wall the solution generically goes like
\be
u_k(y)\sim y^{\alpha+\frac{1}{2}}u_1+y^{\frac{1}{2}-\alpha}u_2\,.
\ee
 We note that if we impose the normalizable boundary condition near $y=0$, then the first solution is normalizable for $\alpha>-1$ and the second solution is normalizable for $\alpha<1$. In particular, both are normalizable in the domain $-1<\alpha<1$. In this case, one needs to decide the near wall condition. Also, for $\alpha=0$, we have one solution going like $\sqrt{y}$ and the second solution is $\sqrt{y}\ln y$. 
For us, we choose the solution near the wall to be $\sqrt{y}\,I_{\alpha}(|\vec k|y)$. However, since the gap equation involves coincident Green's function, the final result is independent of the choice. Thus, the momentum space Green's function is
\be
g_k(y,y')=c_k\sqrt{yy'}\Big[\Theta(y-y')K_{\alpha}(|\vec k|y)I_{\alpha}(|\vec k|y')+\Theta(y'-y)K_{\alpha}(|\vec k|y')I_{\alpha}(|\vec k|y)\Big]\,.
\ee
The discontinuity equation determines the constant $c_k$, and we obtain $c_k=1$.  We can also calculate the Wronskian of the solution
\be
W_k(y)=\p_y\Big(\sqrt{y}K_{\alpha}(|\vec k|y)\Big)\sqrt{y}I_{\alpha}(|\vec k|y)-\p_y\Big(\sqrt{y}I_{\alpha}(|\vec k|y)\Big)\sqrt{y}K_{\alpha}(|\vec k|y)\,,
\ee
which evalutes to $W_k(y)=-1$. Thus, the Green's function is
\be\label{ZeroTempGreensFn.1}
G(\vec x,y,\vec x',y')=\int\frac{d^2k}{(2\pi)^2}\sqrt{yy'}e^{i\vec k\cdot(\vec x-\vec x')}\Big[\Theta(y-y')K_{\alpha}(|\vec k|y)I_{\alpha_+}(|\vec k|y')+\Theta(y'-y)K_{\alpha}(|\vec k|y')I_{\alpha}(|\vec k|y)\Big]\,.
\ee
Evaluating at the coincident point, the Green's function becomes
\be
G(\vec x,y,\vec x,y)=\int\frac{d^2k}{(2\pi)^2}yK_\alpha(|\vec k|y)I_\alpha(|\vec k|y)\,.
\ee
Now, renormalizing the Green's function by subtracting the massless Green's function, i.e. with $\sigma_0=0$, we obtain the renormalized gap equation which is
\be
G_{ren}(x,x)=\int\frac{d^2k}{(2\pi)^2}(yK_\alpha(|\vec k|y)I_\alpha(|\vec k|y)-\frac{1}{2k})=-\frac{\alpha}{2y}=0\,.
\ee
Thus, the solution for the gap equation~\eqref{GapEq} is
\be
\sigma_0=+1\,,\quad\Rightarrow\quad\sigma(y)=-\frac{1}{(2y)^2}\,.
\ee
\subsection{$T\neq0$ analysis}
Next, we want to solve the gap equation at finite temperature. Clearly, the solution of the gap equation must satisfy
\be
\sigma(y)\rightarrow m^2_{th}+\mathcal O(e^{-m_{th}y}),\quad \text{for}\quad y>>1\,,
\ee
where $m_{th}=2\ln \frac{1+\sqrt{5}}{2}$ and 
\be
\sigma(y)\rightarrow -\frac{1}{(2y)^2}+\mathcal O(y),\qquad\text{for}\quad y\rightarrow0\,.
\ee
We start with the finite temperature Green's function. The Green's function equation is
\be
(-\p_\tau^2-\p_x^2-\p_y^2+\sigma(x))G(x,x')=\delta^3(x-x')\,.
\ee
Note that in the presence of non-vanishing temperature, $\sigma(x)$ can not just be $\sigma(x)=-\frac{1}{4y^2}$. In fact, writing $\sigma(y)=-\frac{1}{4y^2}+\delta\sigma(y)$, we expect near the boundary, $\delta\sigma(y)$  to have the form
\be
\delta\sigma(y)=\frac{1}{(2y)^2}\sum_{\hat\Delta\neq 0}(2y)^{\hat\Delta}a_{\hat\Delta}\,.
\ee
In terms of the Fourier mode, the coincident Green's function is
\be
G(x,x)=T\sum_{n\in\mathbb Z}\int\frac{dk}{2\pi}g_{q,\sigma}(y,y)\,,
\ee
where $g_q(y,y')$ solves the equation
\be
(-\p_y^2+q^2+\sigma(y))g_{q,\sigma}(y,y')=\delta(y-y'),\quad\text{where}\quad q=\sqrt{n^2+k^2}\,.
\ee
To solve the gap equation, we need to determine the Green's function $g_q(y,y')$. However, the difficulty here is that the form of the function $\sigma(y)$ for all values $y$ is not known, and therefore, it is a much harder problem to construct the Green's function exactly for all values of $y$. Thus, the gap equation becomes (with the same regularization as we did in the zero temperature case)
\be\label{GapEq.}
T\sum_{n\in\mathbb Z}\int_{-\infty}^\infty\frac{dk}{2\pi}g_{q,\sigma}(y,y)-\int\frac{d^2k}{(2\pi)^2}\frac{1}{2k}=0\,.
\ee
Following the $T=0$ analysis, the above can also be written as
\begin{align}
&T\sum_{n\in\mathbb Z}\int_{-\infty}^\infty\frac{dk}{2\pi}g_{q,\sigma}(y,y)-\int\frac{d^2k}{(2\pi)^2}yK_0(|\vec k|y)I_0(|\vec k|y)=0\,,\nn\\
&\Rightarrow T\sum_{n\in\mathbb Z}\int_{-\infty}^\infty\frac{dk}{2\pi}\Big(g_{q,\sigma}(y,y)-g_{q,\sigma_0}(y,y)\Big)+\Delta_T(y)=0\,.
\end{align}
Here
\be\label{DefDeltaT}
\Delta_T(y)=T\sum_{n\in\mathbb Z}\int_{-\infty}^\infty\frac{dk}{2\pi}g_{q,\sigma_0}(y,y)-\int\frac{d^2k}{(2\pi)^2}yK_0(|\vec k|y)I_0(|\vec k|y)
\ee
and $g_{q,\sigma_0}(y,y)$ is the finite temperature Green's function obtained from~\eqref{ZeroTempGreensFn.1} by summing over the thermal images.
More explicitly, starting from the Green's function~\eqref{ZeroTempGreensFn.1}, we have
\begin{align}
G(\tau,x,y,0,x',y')&=\sqrt{yy'}\int_0^\infty\frac{k\,dk}{2\pi}J_0(k\sqrt{\tau^2+( x-x')^2})\Big[\Theta(y-y')K_{\alpha}(ky)I_{\alpha_+}(ky')\nn\\
&\qquad\qquad\qquad\qquad\qquad\qquad\qquad\qquad+\Theta(y'-y)K_{\alpha}(ky')I_{\alpha}(|\vec k|y)\Big]\,,
\end{align}
which at the coincident spatial point becomes
\be
G(\tau,x,y,0,x,y)=\frac{1}{2\pi}\frac{y}{\sqrt{\tau^2}\sqrt{\tau^2+4y^2}}\,.
\ee
Thus, summing over the thermal images, we obtain
\be
G^{thermal}(\tau,\vec x,y,0,\vec x,y)=\frac{1}{2\pi}\sum_{n\in\mathbb Z}\frac{y}{\sqrt{(\tau-n)^2}\sqrt{(\tau-n)^2+4y^2}}\,.
\ee
Subtracting the $T=0$ term, i.e. the $n=0$ term which is the regularization term in~\eqref{DefDeltaT}, then we are left with
\be
\Delta_T(y)=T\sum_{n\in\mathbb Z-\{0\}}\int_{-\infty}^\infty\frac{dk}{2\pi}g_{q,\sigma_0}(y,y)=\frac{y}{\pi}\sum_{n\geq 1}\frac{y}{n\sqrt{n^2+4y^2}}\,.
\ee
Thus, our gap equation reduces to
\be
T\sum_{n\in\mathbb Z}\int_{-\infty}^\infty\frac{dk}{2\pi}\Big(g_{q,\sigma}(y,y)-g_{q,\sigma_0}(y,y)\Big)+\frac{y}{\pi}\sum_{n\geq 1}\frac{y}{n\sqrt{n^2+4y^2}}=0\,.
\ee 
Solving the above generically is a much harder non-linear problem, and we did not succeed. One could, however, solve the above numerically and guess a form of the function $\sigma(y)$. To proceed analytically, however, we make two approximations: 1) We split $\sigma(y)=-\frac{1}{(2y)^2}+\delta\sigma(y)$ and work first order in $\delta\sigma(y)$. 2) We replace the thermal sum in the first term of the gap equation by the integration i.e. $T\sum_n\rightarrow\int\frac{d\omega}{2\pi}$. Clearly, these approximations are justifiable near the wall or $Ty\rightarrow0$. With these approximations, we can solve the gap equation and obtain the form of $\delta\sigma(y)$. As we will see below, it gives the non-trivial expansion in $y$ that includes the displacement operator; however, it fails to give the thermal mass or near $y\rightarrow\infty$ behaviour. 

\ndt{\bf Near-wall approximation :} With these approximations, the gap equation we want to solve is
\be
\int\frac{d^2k}{(2\pi)^2}\Big(g_{q,\sigma}(y,y)-g_{q,\sigma_0}(y,y)\Big)+\frac{y}{\pi}\sum_{n\geq 1}\frac{1}{n\sqrt{n^2+4y^2}}=0\,.
\ee 
To first order in $\delta\sigma$, we can write
\be
\int\frac{d^2k}{(2\pi)^2}\Big(g_{q,\sigma}(y,y)-g_{q,\sigma_0}(y,y)\Big)=-\int\frac{d^2k}{(2\pi)^2}\int dy'g_{q,\sigma_0}(y,y')^2\delta\sigma(y')\,.
\ee
The gap equation then becomes
\be\label{GapEqMellin.1}
\int_0^\infty dy' K(y,y')\delta\sigma(y')=\Delta_T(y)\,,
\ee
where
\be
K(y,y')=\int\frac{d^2k}{(2\pi)^2}g_{q,\sigma_0}(y,y')^2=yy'\int\frac{d^2k}{(2\pi)^2}I^2_0(qy_<)K^2_0(qy_>)\,.
\ee
Here $y_<=min(y,y'),\, y_>=max(y,y')$ and $q=|k|$. Integrating the above, we obtain
\be
K(y,y')=\frac{1}{4\pi}\tanh^{-1}\Big(\frac{y_<}{y_>}\Big)\,.
\ee
Next, we translate the integral gap equation~\eqref{GapEqMellin.1} into the Mellin space. For this, we define
\be
\delta\sigma(y)=\int_{\g-i\infty}^{\g+i\infty}\frac{dz}{2\pi i}S(z)y^{z}\,.
\ee
The boundary conditions fix the region of analyticity of the Mellin function $S(z)$. As $y\rightarrow\infty$, $\delta\sigma(y)\rightarrow \text{const.}+\mathcal O(e^{-m_{th}y})$ and near the wall $\delta\sigma(y)$ should diverge slower than $\frac{1}{y^2}$. These imply the region of analyticity to be $\g\in(-1,0)$. Then, performing the integration over $y'$, the gap equation can be simplified in the form
\be\label{GapEqMellin.2}
-\frac{1}{8}\int_{\g-i\infty}^{\g+i\infty}\frac{dz}{2\pi i}\frac{S(z)}{1+z}y^{1+z}\cot\frac{\pi z}{2}=\Delta_T(y)\,.
\ee
Similarly, let us define the Mellin transform of the function $\Delta_T(y)$, which is
\be
T(u)=\int_0^\infty\frac{dy}{y}y^{-u}\Delta_T(y)=\frac{1}{\pi^{\frac{3}{2}}}\zeta(1+u)2^{u-2}\Gamma(\frac{1-u}{2})\Gamma(\frac{u}{2})\,.
\ee
Clearly, the function is analytic in the region $0<\text{Re}\,u<1$. The inverse transform is
\be
\Delta_T(y)=\int_{\epsilon-i\infty}^{\epsilon+i\infty}\frac{du}{2\pi i}T(u)y^u\,,
\ee
with $0<\epsilon<1$. Then, substituting the above in~\eqref{GapEqMellin.2} and comparing both sides, we obtain
\be
S(z)=-\frac{8(1+z)}{\cot\frac{\pi z}{2}}T(z+1)=\frac{4\Gamma(2+z)\zeta(z+2)}{\cos\frac{\pi z}{2}\,\Gamma(1+\frac{z}{2})^2}\,.
\ee
The above is the solution for the gap equation and determines $\sigma(y)$ to first order in the approximation. The function $S(z)$ has poles at $z=2k+1$. Therefore, near the wall (i.e. $y\rightarrow 0$) we obtain
\be
\delta\sigma(y)=\frac{8}{\pi}\sum_{k=0}^\infty(-1)^k\frac{\Gamma(3+2k)\zeta(2k+3)}{\Gamma(\frac{3}{2}+k)^2}y^{2k+1}\,.
\ee
Thus, the complete profile in the near wall approximation is
\begin{align}
\sigma(y)&=-\frac{1}{(2y)^2}+\frac{32}{(2y)^2\pi}\sum_{k=0}^\infty(-1)^k\frac{\Gamma(3+2k)\zeta(2k+3)}{\Gamma(\frac{3}{2}+k)^2}y^{2k+3}\,,\nn\\
&=-\frac{1}{(2y)^2}+\frac{1}{(2y)^2}\Big(\frac{256}{\pi^2}\zeta(3)y^3-\frac{4096}{3\pi^2}\zeta(5)y^5+....\Big)\,.
\end{align}
We first note that only odd powers of $y$ appear in the expansion and corresponding the scaling dimensions of the boundary operators are $\hat\Delta=2k+3$. Specifically, the displacement operator appears for $k=0$ for which the coefficient of $(2y)^3$ is
\be\label{Displ.Coeff.NWallApprx}
(\m^{\sigma}_{\hat D}b_{\hat D})_{N.wallappx}=\frac{32}{\pi^2}\zeta(3)\,.
\ee
We can compare the above with the known results aviablable in the literature. From the Ward identity, we have the result~\eqref{BoundaryOPED} that fixes the coefficient of the displacement operator in the boundary OPE expansion for the $\sigma$-field which is
\be
\m^{\sigma}_{\hat D}=\frac{1}{2\pi C_D}\,.
\ee
Thus, the coefficient we expect infront of $(2y)^3$ is~\cite{Giombi:2020rmc, Sachdev:1993pr, Iliesiu:2018fao}
\be\label{Corr.CoefficintD}
\m^{\sigma}_{\hat D}b_{\hat D}=\frac{P}{2\pi C_D}=\frac{4}{5}\frac{32\zeta(3)}{\pi^2}\,.
\ee
We see that our near-wall approximation differs from the $N=\infty$ result of the $O(N)$-model by the factor of $\frac{4}{5}$. Furthermore, looking at the Mellin transform of the function $G(y)=(2y)^2\sigma(y)$, we obtain
\be
\mathcal M_{\sigma}(s)=-\frac{8\Gamma(\frac{1+s}{2})\zeta(s)}{\sqrt{\pi}\cos\frac{\pi s}{2}\,\Gamma(\frac{s}{2})}\,.
\ee
The Mellin function is analytic in the strip $1<\text{Re}s<3$, hitting the pole at $s=3$ corresponding to the displacement operator. Also, we find that there is no pole at $s=\Delta_\sigma=2$, which implies the absence of the thermal mass.

\ndt{\bf Background and near-wall approximation:} We observe that, probably, it was too much to ask in the near-wall approximation to obtain both $\m^{\sigma}_{\hat D}b_{\hat D}$ and the thermal mass $m_{th}$. In the following, we change the previous analysis. Rather than working about the background  $\sigma_0=-\frac{1}{4y^2}$, we choose the field $\sigma$ to be
\be
\sigma(y)=\sigma_1(y)+\delta u(y)=m_{th}^2-\frac{1}{(2y)^2}+\delta u(y)\,.
\ee
We will see that when $m_{th}$ is chosen to be equal to the thermal mass $(=\ln\frac{3+\sqrt{5}}{2})$, it produces the value of $\m^{\sigma}_{\hat D}b_{\hat D}$ consistent with~\eqref{Corr.CoefficintD}. The gap equation~\eqref{GapEq.} can be written as
\be
\sum_{n\in\mathbb Z}\int_{-\infty}^\infty\frac{dk}{2\pi}\Big(g_{q,\sigma}(y,y)-g_{q,\sigma_1}(y,y)\Big)+R(y)=0\,.
\ee
In the above, $g_{q,\sigma_1}(y,y)$ is the Green's function consrtucted on the background $\sigma_1(y)$. Also, the remainder term $R(y)$ is
\be
R(y)=\sum_{n\in\mathbb Z}\int_{-\infty}^\infty\frac{dk}{2\pi}g_{q,\sigma_1}(y,y)-\int\frac{d^2k}{2\pi}yI_0(ky)K_0(ky)\,.
\ee
By explicityly solving for the modes on the background $\sigma_1$, the momentum space Green's function is
\be
g_{q,\sigma_1}(y,y')=\sqrt{yy'}I_0(My_<)K_0(My_>)\,,
\ee
where $M^2=k^2+\omega_n^2+m_{th}^2$. We first evaluate the remainder and, as previously done, perform the Mellin transformation. In order to compute the remiander, we first evaluate it at $T=0$ and then the resultant is extended to the finite temperature by summing over the termal images. Thus, we want to evaluate
\be
\int\frac{d^2k}{(2\pi)^2}e^{i\vec k\cdot\vec x}g_{q,\sigma}(y,y)=y\int\frac{d^2k}{(2\pi)^2}e^{i\vec k\cdot\vec x}I_0(My)K_0(My)\,.
\ee
Using the identity
\be
yI_0(My)K_0(My)=y\int_0^{2\pi}\frac{d\theta}{2\pi}K_0(2My\sin\frac{\theta}{2})\,,
\ee
we obtain
\begin{align}
\int\frac{d^2k}{(2\pi)^2}e^{i\vec k\cdot\vec x}g_{q,\sigma}(y,y)&=y\int_0^{2\pi}\frac{d\theta}{2\pi}\int_0^\infty\frac{kdk}{2\pi}J_0(k |x|)K_0(2My\sin\frac{\theta}{2})\,,\nn\\
&=\frac{y}{2}\int_0^{2\pi}\frac{d\theta}{2\pi}\int_0^\infty\frac{dt}{t}\int_0^\infty\frac{kdk}{2\pi}J_0(k |x|)e^{-t-\frac{M^2\rho^2}{4t}}\,,\nn\\
&=y\int_0^{2\pi}\frac{d\theta}{2\pi}\int_0^\infty\,dt\frac{1}{\rho^2}e^{-(1+\frac{|x|^2}{\rho^2})t-\frac{m_{th}^2\rho^2}{4t}}\,,\nn\\
&=y\int_0^{2\pi}\frac{d\theta}{2\pi}\frac{m_{th}}{\sqrt{\rho^2+|x|^2}}K_1(m_{th}\sqrt{\rho^2+|x|^2})\,.
\end{align}
Here $\rho=2y\sin\frac{\theta}{2}$. Furthermore, it is not difficult to see that the subtraction term in the remainder is just the massless limit of the above result. Thus, continuing to the thermal case by summing over the thermal images, we obtain
\be
\sum_{n\in\mathbb Z}\int_{-\infty}^\infty\frac{dk}{2\pi}g_{q,\sigma_1}(y,y)=y\sum_{n\in\mathbb Z}\int_0^{2\pi}\frac{d\theta}{2\pi}\frac{m_{th}}{\sqrt{\rho^2+|n|^2}}K_1(m_{th}\sqrt{\rho^2+|n|^2})\,.
\ee
Finally we arrived at the remainder term
\be\label{Residual.2}
R(y)=y\int_0^{2\pi}\frac{d\theta}{(2\pi)^2}\Big[\sum_{n\in\mathbb Z}\frac{m_{th}}{\sqrt{\rho^2+|n|^2}}K_1(m_{th}\sqrt{\rho^2+|n|^2})-\frac{1}{\rho^2}\Big]\,.
\ee
Till now, we have been exact in our analysis. Now, we make the following approximation:
\be
\sum_{n\in\mathbb Z}\int_{-\infty}^\infty\frac{dk}{2\pi}\Big(g_{q,\sigma}(y,y)-g_{q,\sigma_1}(y,y)\Big)=-\int_0^\infty dy'\,g_{q,\sigma_0}(y,y')^2\delta u(y')=-\int_0^\infty dy'\,K(y,y')\delta u(y')
\ee
where
\be
K(y,y')=\int\frac{d^2q}{(2\pi)^2}g_{q,\sigma_0}(y,y')^2\,,\quad\text{for}\quad \sigma_0=-\frac{1}{(2y)^2}\,.
\ee
Note the approximation, we have made. Thus, the gap equation becomes
\be
\int_0^\infty dy'\,K(y,y')\delta u(y')=R(y)\,.
\ee
We compare the above gap equation with the gap equation~\eqref{GapEqMellin.1}. We see that the difference is just the remainder term. Again, we work in the Mellin space. We note that
\begin{align}
T_b(z)&=\int^\infty_0\frac{dy}{y}y^{-z}R(y)=\int_0^{2\pi}\frac{d\theta}{(2\pi)^2}\sum_{n\in\mathbb Z}\int^\infty_0\,dy\,y^{-z}\frac{m_{th}}{\sqrt{\rho^2+|n|^2}}K_1(m_{th}\sqrt{\rho^2+|n|^2})\,,\nn\\
&=\frac{m_{th}^{\frac{z+1}{2}}\sqrt{\pi}\Gamma(\frac{z}{2})\Gamma(\frac{1-z}{2})}{(2\pi)^2\Gamma(\frac{z+1}{2})}\Big(\sum_{n\geq1}2^{\frac{1+z}{2}}\frac{1}{n^{\frac{1+z}{2}}}K_{\frac{1+z}{2}}(m_{th}n)+\frac{m_{th}^{\frac{z+1}{2}}}{4}\Gamma(-\frac{1+z}{2})\Big)\,.
\end{align}
We have ignored the Mellin transform of the last term in~\eqref{Residual.2}, as it vanishes after analytic contrinuation. The Mellin function $T_b(u)$ is analytic in the strip $0<\text{Re}z<1$.
Then, following the same procedure as before, defining $\delta u(y)=\int_{\g-i\infty}^{\g+i\infty}\frac{dz}{2\pi i}S(z)y^{z}$, we obtain
\begin{align}
S(z)&=-\frac{8(1+z)}{\cot\frac{\pi z}{2}}T_b(z+1)\,,\nn\\
&=-\frac{8(1+z)}{\cot\frac{\pi z}{2}}\frac{m_{th}^{\frac{z+2}{2}}\sqrt{\pi}\Gamma(\frac{z+1}{2})\Gamma(-\frac{z}{2})}{(2\pi)^2\Gamma(\frac{z+2}{2})}\Big(\sum_{n\geq1}2^{\frac{z+2}{2}}\frac{1}{n^{\frac{z+2}{2}}}K_{\frac{z+2}{2}}(m_{th}n)+\frac{m_{th}^{\frac{z+2}{2}}}{4}\Gamma(-\frac{z+2}{2})\Big)\,,\nn\\
&=\frac{8(1+z)}{\cos\frac{\pi z}{2}}\frac{m_{th}^{\frac{z+2}{2}}\pi^{\frac{3}{2}}\Gamma(\frac{z+1}{2})}{(2\pi)^2\Gamma(\frac{z+2}{2})^2}\Big(\sum_{n\geq1}2^{\frac{z+2}{2}}\frac{1}{n^{\frac{z+2}{2}}}K_{\frac{z+2}{2}}(m_{th}n)+\frac{m_{th}^{\frac{z+2}{2}}}{4}\Gamma(-\frac{z+2}{2})\Big)\,,
\end{align}
The above provides the profile for $\sigma(y)$. Let us next see if we can obtain the correct value of the $\m^{\sigma}_{\hat D}b_{\hat D}$ corresponding to the displacement operator.
For this, we need to calculate the residue at the pole $z=1$. We obtain
\be
\underset{z=1}{\text{Res}}\,S(z)=-\frac{64}{\pi^2}(m_{th}Li_2(e^{-m_{th}})+Li_3(e^{-m_{th}}))-\frac{32m_{th}^3}{3\pi^2}\,.
\ee
Thus, we get
\be
(\m^{\sigma}_{\hat D}b_{\hat D})_{b.wallappx}=\frac{32}{\pi^2}(m_{th}Li_2(e^{-m_{th}})+Li_3(e^{-m_{th}}))+\frac{16m_{th}^3}{3\pi^2}\,.
\ee
If we evaluate the above for $m_{th}=0$, we obtain
\be
(\m^{\sigma}_{\hat D}b_{\hat D})_{b.wallappx}\underset{m_{th}=0}{=}\frac{32}{\pi^2}\zeta(3)\,,
\ee
which is exactly the result obtained in the previous approximation, see~\eqref{Displ.Coeff.NWallApprx}.
On the otherhand if we evaluate the above for $m_{th}=\ln\frac{3+\sqrt{5}}{2}$, then we obtain
\be
(\m^{\sigma}_{\hat D}b_{\hat D})_{b.wallappx}\underset{m_{th}=\ln\frac{3+\sqrt{5}}{2}}{=}\frac{128}{5\pi^2}\zeta(3)\,.
\ee
This is excatly the result we were looking for. 
\subsection{Numerical solution of the gap equation}
\label{sec:numerics}
In the previous section, we have the solution up to first order. Clearly, one can see that getting the complete profile of $\sigma$, is difficult to achieve. Here we solve the gap equation~\eqref{GapEq} numerically and determine $\sigma(y)$ for all values of $y$. In this section, we follow the convention of the paper where we set $\beta=1$, i.e.\ $T=1$, and so all the lengths are measured in the units of $1/T$. Thus, the thermal images sit at $\tau=n$, and the Matsubara frequencies are $\omega_n=2\pi n$. As before, we write $\sigma(y)=-\frac{1}{4y^2}+\delta\sigma(y)$, where $\sigma$ must follow the asymptotics discussed previously.

We start with the Fourier representation of $G(x,x)$ and the differential equation for $g_{q,\sigma}$, where $q^2=\omega_n^2+k^2$ with $\omega_n=2\pi n$. We write the potential in this equation as $q^2+\sigma=p^2+D(y)$, where
\be
p^2=q^2+m_{th}^2\,,\qquad D(y)=\sigma(y)-m_{th}^2\,.
\ee
Here $m_{th}^2$ is the value of $\sigma$ far from the boundary. We do not fix $m_{th}$ to the solution of the bulk gap equation by hand, rather we set $m_{th}$ as free and see what value emerges out of the solution. Far from the boundary, we have the bulk Green's function for each mode, $g_{q,\sigma}(y,y)\to1/(2p)$, and the bulk thermal coincident propagator with mass $m_{th}$ is obtained by summing over the thermal modes. Subtracting it mode by mode, the gap equation~\eqref{GapEq} becomes
\be
y\Big[\sum_{n\in\mathbb Z}\int\frac{dk}{2\pi}\Big(g_{q,\sigma}(y,y)-\frac{1}{2p}\Big)\Big]+y\Big[\sum_{n\in\mathbb Z}\int\frac{dk}{2\pi}\frac{1}{2p}-\int\frac{d^2k}{(2\pi)^2}\frac{1}{2k}\Big]=0\,
\ee
Let us comment on the second bracket term. Note that the bracketed term is independent of $y$. If we evaluate this, it gives the renormalized coincident bulk Green's function, $G^{bulk}_{ren}(m_{th})=-\frac{1}{4\pi}\big[m_{th}+2\ln\big(1-e^{-m_{th}}\big)\big]$. Since, $g_{q,\sigma}(y,y)\sim \frac{1}{2p}$ for $y>>1$, the gap equation redces to $G^{bulk}_{ren}(m_{th})=0$ whose solution is  $m_{th}=\ln\frac{3+\sqrt{5}}{2}=0.962424$. 
Thus, effectively our gap equation is
\be\label{GapRen}
\mathcal R(y)=y\Big[\sum_{n\in\mathbb Z}\int\frac{dk}{2\pi}\Big(g_{q,\sigma}(y,y)-\frac{1}{2p}\Big)\Big]=0\,.
\ee
We solve the above gap equation keeping $m_{th}$ as a free parameter and will see that the above also fixes the value of the parameter.

For a fixed value of $p$, we look for the solution of the differential equation
\be
-u''+(p^2+D)u=0\,.
\ee 
Let $u_A$ be the solution which is regular at $y=0$, and $u_B$ be the solution which decays as $y\to\infty$. At $T=0$, as discussed previously, we have $u_A\propto\sqrt y\,I_\alpha$ and $u_B\propto\sqrt y\,K_\alpha$ as the solutions, and the Green's function $g_{q,\sigma}(y,y')$ was  $\frac{u_A(y_<)u_B(y_>)}{\mathcal{W}}$. The Wronskian $\mathcal{W}$ fixes the discontinuity in $\p_yg_{q,\sigma}$ at $y=y'$. At coincident points, the Green's function can be written as
\be\label{gAB}
g_{q,\sigma}(y,y)=\frac{y}{A-B}\,,\qquad \text{where}\quad A=\frac{y\,u_A'}{u_A}\,,\quad\text{and}\quad B=\frac{y\,u_B'}{u_B}\,.
\ee
Both $A$ and $B$ satisfy the first-order Riccati equation, in terms of the variable $s=\ln y$,
\be\label{Riccati}
\frac{dA}{ds}=A-A^2-\frac14+e^{2s}\Big(q^2+\delta\sigma(e^s)\Big)\,.
\ee
They differ only in their boundary conditions. 

To start the numerical analysis, we begin with initial values of the functions $A(s)$ and $B(s)$. Near the boundary, we have $u_A\simeq\sqrt y\,I_0(q_0y)$ where $q_0^2=q^2+\delta\sigma(y_0)$, which is the $\alpha=0$ solution of the $T=0$ analysis, see~\eqref{ZeroTempGreensFn.1}. So, we start at a small value $y_0$ with
\be
A(y_0)=\frac12+\frac{t_0I_1(t_0)}{I_0(t_0)}\,,\qquad t_0=q_0y_0\,.
\ee
Far from the boundary, we start at a large value $Y$ with the decaying solution, i.e.
\be
B(Y)=-Y\sqrt{q^2-\frac{1}{4Y^2}+\delta\sigma(Y)}
\ee
Then we integrate the equation~\eqref{Riccati} outward for $A$ and inward for $B$, and this gives us $g_{q,\sigma}(y,y)$ on a grid of $p$.

At large $p$, the logarithmic derivatives $u_A'/u_A$ and $u_B'/u_B$ have an expansion in $1/p$. Solving the corresponding Riccati equations, we obtain
\be\label{LargeQ}
g_{q,\sigma}(y,y)=\frac{1}{2p}-\frac{D}{4p^3}+\frac{3D^2-D''}{16\,p^5}+\mathcal O(p^{-7})\,,
\ee
up to the boundary corrections of order $e^{-2qy}$. See the appendix~\ref{sec:largep} for more details. Therefore, the expansion~\eqref{LargeQ} holds for $qy\gg1$. To solve the gap equation we use the~\eqref{LargeQ} for large $q$, and below it we use the numeric $g_{q,\sigma}$. The details of the mode sum, the grid in $p$ and the solver are given in appendix~\ref{app:numerics}.

\begin{figure}[t]
\centering
\includegraphics[width=0.49\linewidth]{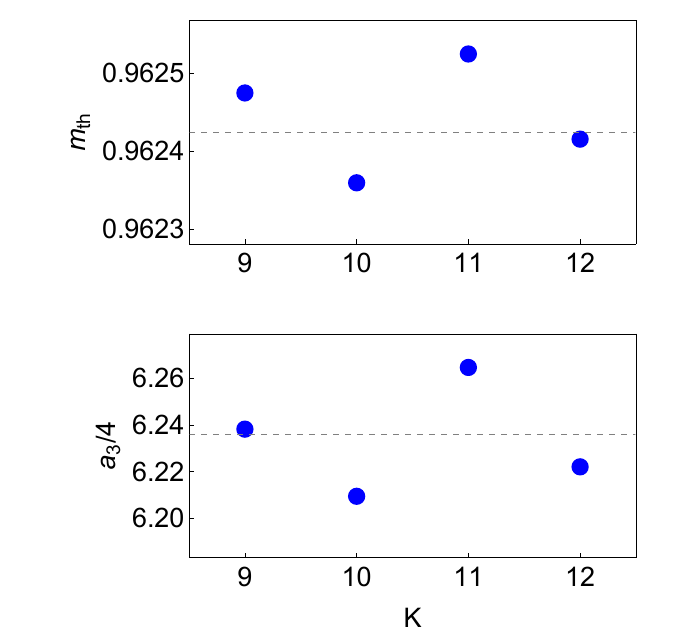}\hfill
\includegraphics[width=0.49\linewidth]{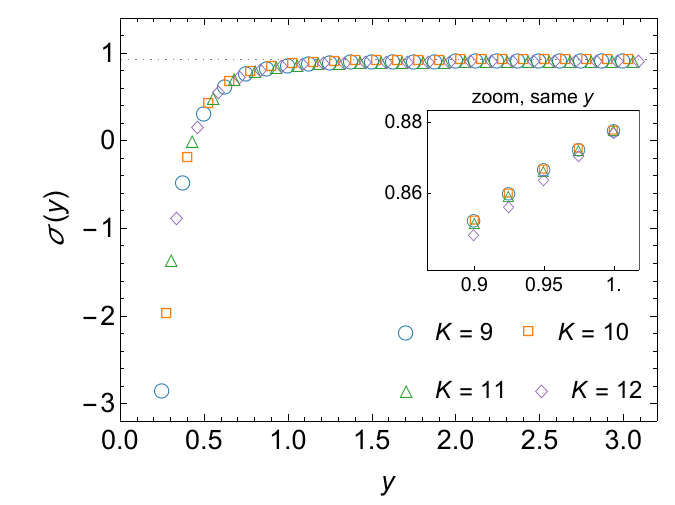}
\caption{(a) The thermal mass $m_{th}$ (upper) and the coefficient $a_3/4$ (lower) obtained from the solution for $K=9,\dots,12$. The dashed lines are the solution $0.962424$ of the bulk gap equation~(3.24) and the Ward value $6.23584$ of~\eqref{Corr.CoefficintD}. (b) The profile $\sigma(y)$ for $K=9,\dots,12$. The dotted line is the bulk value $m_{th}^2$. The inset shows $0.9\le y\le1$, where the difference between the values of $K$ is largest.}
\label{fig:conv}
\end{figure}

Now, we parametrize the thermal part using a trial function with the correct asymptotic behaviour and a few unknown constants to be determined by the gap equation. With $t=\tanh(m_{th}y)$ and $x=2t^2-1$, our ansatz is
\be\label{Ansatz}
\delta\sigma(y)=\Big(m_{th}^2+\frac{1}{4y^2}\Big)t^5+\frac{t}{m_{th}}\,\text{sech}^2(m_{th}y)\Big[\frac{a_3}{4}+\sum_{k=1}^{K}w_k\big(T_k(x)-(-1)^k\big)\Big]\,,
\ee
where $T_k$ are the Chebyshev polynomials, and the parameters are $m_{th}$, $a_3$ and the weights $w_1,\dots,w_K$. As we have seen previously, the boundary operators have odd dimensions. So, we need to construct a function that is odd in $y$ near $y\rightarrow 0$. Since $t$ is odd, and $x$ and $\text{sech}^2(m_{th}y)$ are even in $y$, $\delta\sigma$ contains only odd powers of $y$, as required by the boundary spectrum. At $y=0$, the Chebyshev polynomial evaluates to $T_k(-1)=(-1)^k$ and thus, the sum vanishes. So the coefficient of $y$ in~\eqref{Ansatz} is exactly $a_3/4$. Further, our ansatz for $y\to\infty$ gives $\sigma(y)=m_{th}^2+\mathcal O(e^{-2m_{th}y})$. Given that $x\in[-1,1)$ for $y\in[0,\infty)$, a finite Chebyshev sum covers all values of $y$.

Here, we impose the gap equation $\mathcal R(y_a)=0$ to solve $\{m_{th},a_3,w_1,\dots,w_K\}$ at a set of collocation points $y_a$, for $K=9,\dots,12$. The starting values of these constants are far from the expected ones, so that neither $m_{th}$ nor the Ward value is put in manually. The values of the parameters for each $K$ and the residuals are given in Appendix~\ref{app:numerics}.

\begin{figure}[t]
\centering
\includegraphics[width=0.49\linewidth]{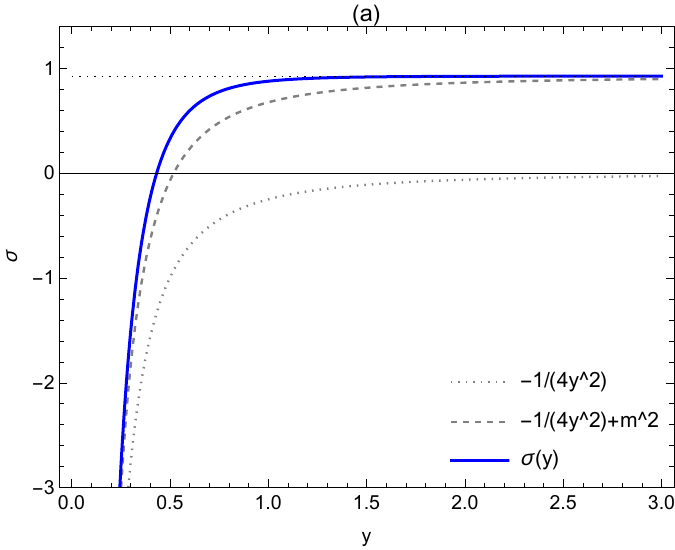}\hfill
\includegraphics[width=0.49\linewidth]{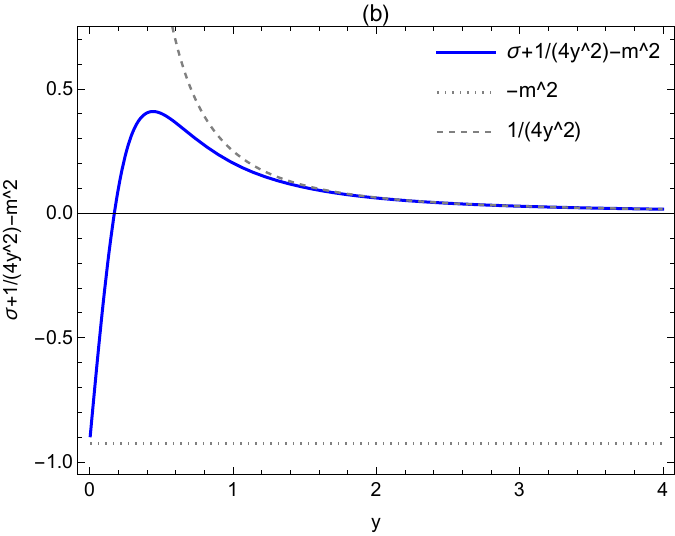}
\caption{(a) The solution $\sigma(y)$ for $K=10$, together with the zero temperature profile $-\frac{1}{4y^2}$ and the superposition $-\frac{1}{4y^2}+m_{th}^2$. The horizontal dotted line is $m_{th}^2$. (b) The difference $\sigma+\frac{1}{4y^2}-m_{th}^2$ between the solution with $K=10$ and the superposition $-\frac{1}{4y^2}+m_{th}^2$. It goes to $-m_{th}^2$ at the boundary, since $\delta\sigma\to0$ there, and to $+\frac{1}{4y^2}$ (dashed) far from the boundary, since $\sigma\to m_{th}^2$ there. Its maximum value is $0.408$ at $y=0.443$.}
\label{fig:profile}
\end{figure}

Numerically, we get a bulk mass of $m_{th} = 0.9624$, which matches the solution of the bulk gap equation: $0.962424$ to $10^{-4}$. Even though we do not impose the bulk gap equation, the thermal mass emerges from the numerical solution. For each values of $K$, we have the error and the standard deviation is $7 \times 10^{-5}$. Similarly, for the coefficient of $y$, we find $a_3/4=6.23$; numerically, it agrees with the analytic value. This coefficient from our near-wall approximation is $\frac{64\zeta(3)}{\pi^2}$, which is off by a factor of $4/5$. At $N\to\infty$ we have the value of $a_3/4=6.23584$. Here, the standard deviation is $0.024$. Since this value was not fed in, it is a non-trivial check of our numerical computations. Both values are shown against $K$ in the figure~\ref{fig:conv}.

The current prescription does not determine all individual weights $w_{k}$. The shift between them is at most $7 \times 10^{-3}$. The profile $\sigma(y)$ itself is stable, even though the higher $w_k$ changes slightly. In figure~\ref{fig:conv}(b), we show $\sigma(y)$ for $K=9,\dots,12$. The four solutions agree to within $4\times10^{-3}$ for all values of $y$, and beyond $y\ge2$ the error is $4\times10^{-4}$.

Near the boundary, $\sigma$ follows the zero temperature profile $-1/(4y^2)$, see table~\ref{tab:sigma}. It changes sign at $y=0.433$ and approaches $m_{th}^2$ exponentially; see figure~\ref{fig:profile}(a). In figure~\ref{fig:profile}(b), we show its difference from the naive superposition $-\frac{1}{4y^2}+m_{th}^2$, which approaches the bulk value only as a power. Thus, at finite temperature, the $-1/(4y^2)$ tail of the $T=0$ profile is screened.
\FloatBarrier

\acknowledgments
The work of M.Chowdhury and R. Gupta is supported by SERB grant CRG/2023/001388. The author acknowledges the use of Anthropic Claude for assistance with selected analytical and numerical computations. The research idea, the problem formulation, interpretation, and conclusions are authors own. The author assumes full responsibility for the content of the work.
\appendix
\section{Details of the numerical solution}
\label{app:numerics}
In this appendix, we give the details of the numerical solution of section~\ref{sec:numerics}. Using~\eqref{LargeQ}, the $k$-integrals are elementary and we have
\be
\int_{k_s}^\infty\frac{dk}{(k^2+M^2)^{3/2}}=\frac{1}{Q_s(Q_s+k_s)}\,,\qquad
\int_{k_s}^\infty\frac{dk}{(k^2+M^2)^{5/2}}=\frac{2+k_s/Q_s}{3Q_s^2(Q_s+k_s)^2}\,,
\ee
with $M^2=\omega_n^2+m_{th}^2$ and $Q_s^2=k_s^2+M^2$. After doing the momentum integral, we do the Matsubara sum explicitly up to $|n|\le N_{max}$. Above the cutoff, we replace the sum by an integral over $\omega>\Omega=2\pi(N_{max}+\frac12)$,  here we use the straightforward integral for large $q$. We take $N_{max}=40$, which gives $\Omega\simeq254.5$.

We compute $g_{q,\sigma}$ on 101 values of $p$ between $m_{th}$ and $2\Omega$, and interpolate in between. We impose $R(y_a)=0$ at 17 collocation points between $y=0.03$ and $y=4$, and solve for $\{m_{th},a_3,w_1,\dots,w_K\}$ by least squares, using the Gauss--Newton iteration. We start with $m_{th}=0.6$, $a_3/4=4$ and $w_k=0$. Then, we check the solution at 40 further points between $y=0.02$ and $y=5$. At the collocation points, the residual is $\max|R|=2\times10^{-7}$--$3\times10^{-6}$, whereas at the 40 further points it is $3$--$4\times10^{-6}$ for $K=9,10,11$ and $3\times10^{-5}$ for $K=12$.

The parameters are given in table~\ref{tab:fit}, the weights in table~\ref{tab:w}, and some values of the profile for $K=10$ in table~\ref{tab:sigma}.
\begin{table}[htbp]
\centering
\begin{tabular}{c c c c}
\hline
$K$ & $m_{th}$ & $a_3/4$ & $\max_a|R(y_a)|$ \\
\hline
9  & 0.962474 & 6.23824 & $3.0\times10^{-6}$ \\
10 & 0.962360 & 6.20943 & $2.2\times10^{-6}$ \\
11 & 0.962524 & 6.26472 & $1.9\times10^{-6}$ \\
12 & 0.962415 & 6.22205 & $2.2\times10^{-7}$ \\
\hline
Exact & 0.962424, & 6.23584 \\
\hline
\end{tabular}
\caption{The parameters of~\eqref{Ansatz} obtained from the numerical solution of the gap equation, with $m_{th}$ and $a_3$ left free. The last row gives the solution of the bulk gap equation and the analytical value of $a_3/4$.}
\label{tab:fit}
\end{table}

\begin{table}[htbp]
\centering
\begin{tabular}{c r r r r}
\hline
$k$ & $K=9$ & $K=10$ & $K=11$ & $K=12$ \\
\hline
1  & $-1.52286$ & $-1.51892$ & $-1.52591$ & $-1.52126$ \\
2  & $0.821422$ & $0.817573$ & $0.823974$ & $0.81886$ \\
3  & $-0.377761$ & $-0.374444$ & $-0.38048$ & $-0.376552$ \\
4  & $0.151927$ & $0.14867$ & $0.15416$ & $0.14994$ \\
5  & $-0.0700043$ & $-0.0673157$ & $-0.0723658$ & $-0.0687845$ \\
6  & $0.0259779$ & $0.0233922$ & $0.0279291$ & $0.0243734$ \\
7  & $-0.0137114$ & $-0.0116906$ & $-0.0158293$ & $-0.0136177$ \\
8  & $0.00442246$ & $0.00244687$ & $0.00577226$ & $0.0016689$ \\
9  & $-0.00304501$ & $-0.00185865$ & $-0.00506473$ & $-0.00218138$ \\
10 &  & $-0.00104982$ & $0.00230124$ & $0.00309899$ \\
11 &  &  & $-0.00202469$ & $-0.00141258$ \\
12 &  &  &  & $-0.00515867$ \\
\hline
\end{tabular}
\caption{The weights $w_k$ of~\eqref{Ansatz} for $K=9,\dots,12$, with $m_{th}$ and $a_3$ as in table~\ref{tab:fit}.}
\label{tab:w}
\end{table}

\begin{table}[htbp]
\centering
\begin{tabular}{l *{8}{r}}
\hline
$y$ & 0.05 & 0.1 & 0.2 & 0.3 & 0.5 & 1.0 & 2.0 & 4.0 \\
\hline
$\sigma$ & $-99.694$ & $-24.411$ & $-5.229$ & $-1.528$ & $0.327$ & $0.878$ & $0.924$ & $0.926$ \\
\hline
\end{tabular}
\caption{The thermal profile for $K=10$. The bulk value is $m_{th}^2=0.926136$.}
\label{tab:sigma}
\end{table}
\FloatBarrier
\section{The expansion at large $p$}
\label{sec:largep}

The numerical integration gives $g_{q,\sigma}(y,y)$ only on a finite
grid of $p$, but the gap equation needs all the modes. At large $p$, we
do not need the numerical solution, because $g_{q,\sigma}(y,y)$ can be
found analytically as a series in $1/p$.

We define the logarithmic derivatives of the two solutions,
\be
v_A=\frac{u_A'}{u_A}=\frac{A}{y}\,,\qquad
v_B=\frac{u_B'}{u_B}=\frac{B}{y}\,,
\ee
so that,
\be\label{gvAvB}
g_{q,\sigma}(y,y)=\frac{1}{v_A-v_B}\,.
\ee
Since $u''=(q^2+\sigma)u$ and $q^2=p^2-m_{th}^2$, both $v_A$ and $v_B$
satisfy
\be\label{veq}
v'+v^2=p^2+\sigma(y)-m_{th}^2\,.
\ee

At large $p$, the term $p^2$ dominates the right hand side, and the
solutions are $u\simeq e^{\pm py}$. The solution $u_A$ grows with $y$, so
$v_A\simeq p$, and $u_B$ decays, so $v_B\simeq-p$. We first find the
corrections to $v_A$. We write
\be
v_A=p+\frac{c_1(y)}{p}+\frac{c_2(y)}{p^2}+\frac{c_3(y)}{p^3}+\dots\,,
\ee
substitute it in~\eqref{veq}, and compare the powers of $p$ on both
sides:
\begin{align}
p^0:&\quad 2c_1(y)=\sigma-m_{th}^2
&&\Rightarrow\quad c_1(y)=\tfrac12(\sigma-m_{th}^2)\,,\nn\\
p^{-1}:&\quad 2c_2(y)+c_1(y)'=0
&&\Rightarrow\quad c_2(y)=-\tfrac14\sigma'\,,\nn\\
p^{-2}:&\quad 2c_3(y)+c_1(y)^2+c_2(y)'=0
&&\Rightarrow\quad c_3(y)=\tfrac18\big[\sigma''-(\sigma-m_{th}^2)^2\big]\,.
\end{align}
The equation~\eqref{veq} contains only $p^2$, so $v_B$ is obtained from
$v_A$ by replacing $p\to-p$,
\be
v_B=-p-\frac{c_1(y)}{p}+\frac{c_2(y)}{p^2}-\frac{c_3(y)}{p^3}+\dots\,.
\ee
In the difference $v_A-v_B$, the $c_2(y)$ terms cancel, and we get
\be
v_A-v_B=2p+\frac{\sigma-m_{th}^2}{p}
+\frac{\sigma''-(\sigma-m_{th}^2)^2}{4p^3}+\mathcal O(p^{-5})\,.
\ee
Finally, we substitute this in~\eqref{gvAvB} and expand in $1/p$,
\be
g_{q,\sigma}(y,y)=\frac{1}{2p}-\frac{\sigma-m_{th}^2}{4p^3}
+\frac{3(\sigma-m_{th}^2)^2-\sigma''}{16\,p^5}+\mathcal O(p^{-7})\,.
\ee
The first term is the one that we subtract in~\eqref{GapRen}. The
expansion uses only the value of $\sigma$ and its derivatives at the
point $y$, so it does not contain the effect of the boundary, which is
of order $e^{-2qy}$. Therefore, it is valid for $qy\gg1$.



\providecommand{\href}[2]{#2}\begingroup\raggedright\endgroup
\end{document}